\documentclass[11pt]{article}
\usepackage[margin=1in]{geometry}
\usepackage{amsmath,amssymb,amsthm,mathtools}
\usepackage[T1]{fontenc}
\usepackage{lmodern,microtype,booktabs,enumitem}
\usepackage{xcolor}
\usepackage[colorlinks=true,linkcolor=blue!45!black,citecolor=blue!45!black,urlcolor=blue!45!black]{hyperref}
\hypersetup{pdftitle={Deterministic Terminal Embeddings via Finite Convex-Hull Tests},pdfauthor={}}
\usepackage{float}

\newtheorem{theorem}{Theorem}[section]
\newtheorem{lemma}[theorem]{Lemma}
\newtheorem{claim}[theorem]{Claim}
\newtheorem{corollary}[theorem]{Corollary}
\newtheorem{fact}[theorem]{Fact}

\theoremstyle{definition}
\newtheorem{definition}[theorem]{Definition}

\newcommand{\R}{\mathbb R}
\newcommand{\Q}{\mathbb Q}
\newcommand{\E}{\mathbb E}
\newcommand{\norm}[1]{\left\|#1\right\|}
\newcommand{\ip}[2]{\left\langle #1,#2\right\rangle}
\newcommand{\conv}{\operatorname{conv}}
\newcommand{\diag}{\operatorname{diag}}
\newcommand{\tr}{\operatorname{tr}}
\newcommand{\NNZ}{\operatorname{NNZ}}
\newcommand{\op}{\mathrm{op}}

\newcommand{\opht}{\operatorname{ht}}

\setlist[enumerate]{itemsep=3pt,topsep=5pt}
\title{Deterministic Terminal Embedding with Optimal Target Dimension for Euclidean Space}
\author{
Kuan Cheng\thanks{School of Computer Science, Peking University. ckkcdh@pku.edu.cn.}
\and 
Jiaqing Zhu\thanks{School of Electronics Engineering and Computer Science, Peking University. zhujiaqing@stu.pku.edu.cn.}
}
\date{}

\begin{document}

\maketitle

\begin{abstract}
\iffalse
We study explicit construction of Terminal embeddings.
Let \(X\subseteq\mathbb{R}^{d}\) be a set of \(n\) terminal points, and let \(0<\varepsilon\leq 1/2\). 
A terminal embedding is a function $F$ mapping $\mathbb{R}^{d}$ to a target space with smaller dimension such that $\forall x\in X, \forall q\in \mathbb{R}^{d}$, $\|F(x)-F(q)\| \in (1\pm \varepsilon)\|x - q\|$. 
Narayanan and Nelson (STOC'19) provided the first efficient randomized Euclidean terminal embedding with optimal target dimension $O\left(\varepsilon^{-2}\log n\right)$. We give deterministic constructions which also attain optimal target dimensions. In the real arithmatic model, its preprocessing time is $O(dn^2)+n^{O(\varepsilon^{-2})}$. In particular,
for every fixed accuracy parameter \(\varepsilon\), the preprocessing time is polynomial in the input size. We also derive a deterministic algorithm from the same framework given finite precision of input, with polynomial runtime for fixed constant \(\varepsilon\).
Our construction replaces the randomized projection in the
Narayanan--Nelson extension scheme with a finite collection of norm-preservation tests on empirical averages.  It also replaces the existential correlation-lifting argument by an explicit projected subgradient descent procedure for computing the extension vector.
\fi

We study explicit construction of Terminal embeddings.
Let \(X\subseteq\mathbb{R}^{d}\) be a set of \(n\) terminal points, and let \(0<\varepsilon\leq 1/2\). 
A terminal embedding is a function $F$ mapping $\mathbb{R}^{d}$ to a target space with smaller dimension such that $\forall x\in X, \forall q\in \mathbb{R}^{d}$, $\|F(x)-F(q)\| \in (1\pm \varepsilon)\|x - q\|$. 
Narayanan and Nelson (STOC'19) provided the first efficient randomized Euclidean terminal embedding with optimal target dimension $O\left(\varepsilon^{-2}\log n\right)$. We give deterministic terminal embeddings which also attain optimal target dimensions. 
In particular, in the real arithmetic model, we give a deterministic construction with preprocessing time $O(dn^2)+n^{O(\varepsilon^{-2})}$. 
For every fixed constant \(\varepsilon\), this is polynomial in $n$. 
We also derive a deterministic terminal embedding for finite precision computations, again with polynomial running time for any fixed constant \(\varepsilon\).
A main technical ingredient of our construction is that we reduce additive norm preservation over a convex hull to relative norm preservation on a finite family of empirical averages.
By choosing the relative-error tolerance according to the number of points in each empirical average, we can enforce these tests deterministically using pessimistic estimators while attaining the optimal target dimension.

\end{abstract}

% Replacement for the opening of intro.tex, from \section{Introduction}
% up to (but not including) \paragraph{Some notations}.
% Keep the notation paragraph, Main results, and all subsequent text unchanged.
% Append intro_added_references.bib to the existing ref.bib.

\section{Introduction}

Dimensionality reduction is a basic tool for designing algorithms on
high-dimensional data.  By replacing the input with a lower-dimensional
representation that preserves the relevant geometry, one can reduce the
space and computation required by subsequent algorithms.  A cornerstone
of this approach is the Johnson--Lindenstrauss (JL) lemma~\cite{JL84}:
for every set $X\subseteq\mathbb{R}^d$ of $n\geq2$ points and every
$0<\varepsilon<1$, there is a linear map
$A:\mathbb{R}^d\to\mathbb{R}^m$, with
$m=O(\varepsilon^{-2}\log n)$, such that
\[
    (1-\varepsilon)\norm{x-y}
    \leq \norm{Ax-Ay}
    \leq (1+\varepsilon)\norm{x-y}
    \qquad\text{for all }x,y\in X.
\]
The target dimension is independent of the ambient dimension $d$, and
matching lower bounds are known for a broad range of the
parameters~\cite{LN17,AK17}. In fact, random projections provide a simple and efficient way to
obtain this guarantee \cite{JL84}, and have become central to algorithms for
high-dimensional proximity problems~\cite{IM98}.  Their computational
importance has also motivated fast and sparse transforms, which reduce
the cost of applying the embedding~\cite{AC06,DKS10,KN14}.

In many applications, however, preserving the geometry of the input
alone is insufficient.  Consider a data structure that preprocesses a
fixed database $X$ and subsequently receives a query
$q\in\mathbb{R}^d$.  The relevant distances are those from $q$ to the
points of $X$, whereas the usual JL guarantee concerns only pairs
already in $X$.  For any fixed query chosen independently of a random
projection, concentration and a union bound can preserve these
additional distances with high probability.  This argument does not
give a single embedding that works for every possible query, including
queries chosen after inspecting the embedding or previous answers.
The distinction is especially relevant in adaptive computations, where
fixed-input guarantees for linear sketches can fail~\cite{HW13}.
It is therefore natural to ask whether a low-dimensional representation
of a finite data set can remain valid for all future queries.

\paragraph{Terminal dimensionality reduction.}
Terminal embeddings formalize this stronger requirement.  Given a set
$X=\{x_1,\ldots,x_n\}\subseteq\mathbb{R}^d$ of designated terminals,
an $\varepsilon$-terminal embedding is a map
$F:\mathbb{R}^d\to\mathbb{R}^m$ satisfying
\[
    (1-\varepsilon)\norm{q-x_i}
    \leq \norm{F(q)-F(x_i)}
    \leq (1+\varepsilon)\norm{q-x_i}
    \qquad
    \text{for every }i\in[n]\text{ and }q\in\mathbb{R}^d.
\]
Thus the terminal images are fixed once and for all, and the guarantee
holds simultaneously over the entire query space.  No preservation of distance is
required for a pair of nonterminal points.  This distinction is
essential: preserving all distances in $\mathbb{R}^d$ would preclude
dimension reduction.  Moreover, even the terminal guarantee forces
$F$ to be nonlinear when $m<d$, since a nonzero kernel vector of a
linear map would give a query with the same image as a terminal.

Elkin, Filtser, and Neiman introduced terminal embeddings and obtained,
among other results, Euclidean terminal embeddings with constant
distortion in $O(\log n)$ dimensions~\cite{EFN15}.  Mahabadi,
Makarychev, Makarychev, and Razenshteyn subsequently developed outer
bi-Lipschitz extensions and used them to obtain relative error
$\varepsilon$ in $O(\varepsilon^{-4}\log n)$
dimensions~\cite{MMMR18}.  Narayanan and Nelson improved the dimension
to $O(\varepsilon^{-2}\log n)$~\cite{NN19}, matching the classical JL
bound by a random construction.  Their analysis
identifies a sufficient condition on a linear projection of the
terminals: additive norm preservation on the convex hull of the
normalized differences between terminals.  A suitable random projection
satisfies this condition with high probability, after which a nonlinear
extension supplies the terminal guarantee.

%The uniform guarantee is useful beyond nearest-neighbor queries.  
In $k$-median and $k$-means clustering, the data points are fixed but the
candidate centers range over the ambient space.  Terminal embeddings
preserve the distance from every data point to every candidate center,
and therefore preserve the cost of each original candidate solution
under its image.  This property has become an important ingredient in
constructing coresets whose size is independent of the ambient
dimension~\cite{HV20,BJKW21,CSS21}.  It also appears in deterministic
algorithms for high-dimensional clustering~\cite{CSS23}.  Further work
extends terminal embeddings to possibly infinite sets, including
low-dimensional manifolds~\cite{CIR24}, and to line segments with
applications to time-series clustering~\cite{MRSS26}.

There are two distinct computational costs associated with a terminal
embedding: constructing its representation from $X$, and evaluating it
at a new query.  The existence of a low-dimensional map does not by
itself make either task efficient.  The extension constructions
of~\cite{MMMR18,NN19} allow query evaluation by solving a convex
program.  Cherapanamjeri and Nelson addressed the cost of this step,
giving an almost linear-space data structure with a randomized query
algorithm that produces a valid terminal image with high probability.
Its running time has sublinear dependence on $n$, for fixed
$\varepsilon$, while retaining the optimal target
dimension~\cite{CN21}.  Their algorithm also accommodates adaptively
chosen queries.  These developments make it natural to study the
algorithmic requirements of terminal dimensionality reduction alongside
its geometric guarantees.

\paragraph{Deterministic construction.}
For ordinary dimensionality reduction, removing randomness has a long
history.  
Sivakumar obtained polynomial-time derandomizations of the JL
lemma using pseudorandomness for space-bounded
computation~\cite{Siv02}.  Engebretsen, Indyk, and O'Donnell gave a fast
deterministic construction with applications to some approximation
algorithms~\cite{EIO02}.
Bhargava and Kosaraju developed a pessimistic-estimator approach~\cite{BK05} to derandomize the random sign projection.  
Dadush, Guzm\'an, and
Olver subsequently gave a fast deterministic construction of sparse JL
transforms~\cite{DGO18}.  These algorithms choose a projection that
satisfies norm-preservation requirements for an explicitly given finite
collection of vectors.  In the ordinary JL setting, applying such an
algorithm to the terminal differences suffices.

The situation for terminal embeddings is more subtle.  The construction
of Mahabadi et al.~\cite{MMMR18} already admits a deterministic
polynomial-time implementation in
$O(\varepsilon^{-4}\log n)$ dimensions.  The improvement to
$O(\varepsilon^{-2}\log n)$ dimensions in~\cite{NN19}, however, uses
randomness to choose the initial projection.  Once that projection has
the required convex-hull property, the guarantee holds for all queries;
there is no need to make a fresh random choice for each extension.
The unresolved algorithmic step in this approach is therefore to find
a suitable projection deterministically at the optimal dimension.
This leads to the following question:
\begin{quote}
\itshape
Can one deterministically construct a Euclidean terminal embedding into
$O(\varepsilon^{-2}\log n)$ dimensions in time polynomial in $n$ and
$d$ for every fixed $\varepsilon>0$?
\end{quote}
On the other hand, a main advantage of removing randomness is that the failure probability is 0. Or in other words, one can make sure the derived embedding is definitely a desired terminal embedding. Notice that one is not sure about this for randomized constructions since it is generally unclear how to check the terminal embedding property especially when the target dimension is close to optimal.

The existing finite-set derandomizations do not immediately answer the
question for derandomization.  At the required accuracy, preserving the terminal
differences alone does not directly certify the uniform convex-hull
condition used in the optimal-dimensional construction.  A natural
intermediate question is whether this condition can be enforced through
a finite family of norm-preservation requirements without increasing
the target dimension.  How large must such a family be, and what
tradeoff does its size impose between preprocessing time, accuracy, and
dimension?

Finally, an algorithmic treatment should account for the representation
of the input and output.  For rational terminals and rational queries,
a construction in
the real-arithmetic model leaves open how accurately its intermediate
quantities must be computed and how rounding affects the terminal
guarantee.  Can the preprocessing and query evaluation be implemented
deterministically in time polynomial in their encoding lengths for
fixed $\varepsilon$, while preserving the same dimension and
multiplicative distance guarantee?

\subsection{Main results}

Our first result is in the real-arithmetic model, where we assume that each addition, subtraction, multiplication, division and comparison of real numbers takes a unit time. Evaluations of the square root and exponential functions are also treated as unit time operations.
\iffalse
\begin{theorem}[Deterministic terminal embedding]
\label{thm:main-result}
Let \(X=\{x_1,\ldots,x_n\}\subseteq\mathbb{R}^d\) be a set of
distinct points, let \(n\ge 2\), and let
\(0<\varepsilon\le 1/2\).  For every integer
\(S\) as a power of 2 satisfying
\( 2\le S\le \left(\frac{\varepsilon}{6}\right)^{-2},\)
there is a deterministic algorithm that constructs a map
\( F:\mathbb{R}^d\longrightarrow\mathbb{R}^{m+1} \)
with the following properties.
\begin{itemize}
    \item For every terminal \(x_i\in X\) and every query point
\(q\in\mathbb{R}^d\),
\[
    (1-\varepsilon)\norm{q-x_i}
    \le
    \norm{F(q)-F(x_i)}
    \le
    (1+\varepsilon)\norm{q-x_i}.
\]
   \item The target dimension satisfies \( m+1=
    O\left(\frac{\varepsilon^{-4}}{S}\log n\right), \) where \(\eta=\frac{\varepsilon}{6}\) and \( m=
    \left\lceil
       \frac{512\eta^{-4}}{S}
       \log\bigl(32n(n-1)\bigr)
    \right\rceil,\)
\end{itemize}
Let
\[ L=
    n\sum_{\substack{1\le s\le S\\s\text{ dyadic}}}
       (2n-2)^s
\]
be the number of finite norm-preservation tests used by the
construction.  In the arithmetic-operation model, the preprocessing
time is
\( O\bigl(dn^2+mrL\bigr),\)
and the image of an arbitrary query point can be computed in
\(
    O\bigl(nd+nm\eta^{-2}\bigr)
    =
    O\left(
        nd+\frac{n\varepsilon^{-6}}{S}\log n
      \right)
\)
arithmetic operations.  The construction is deterministic once all
tie-breaking rules have been fixed.
\end{theorem}
\fi

\begin{theorem}[Deterministic terminal embedding, real version]
\label{thm:main-result-real}
Let \(X=\{x_1,\ldots,x_n\}\subseteq\mathbb{R}^d\) be a set of
distinct points,  and let
\(0<\varepsilon\le 1/2\).  For every integer
\(S\) satisfying
\( 2\le S\le \left(\frac{\varepsilon}{6}\right)^{-2},\)
there is a deterministic algorithm that constructs a map
\( F:\mathbb{R}^d\longrightarrow\mathbb{R}^{m} \)
with the following properties.
\begin{itemize}
    \item For every terminal \(x_i\in X\) and every query point
\(q\in\mathbb{R}^d\),
\[
    (1-\varepsilon)\norm{q-x_i}
    \le
    \norm{F(q)-F(x_i)}
    \le
    (1+\varepsilon)\norm{q-x_i}.
\]
   \item The target dimension satisfies \( m=
    O\left(\frac{\varepsilon^{-4}}{S}\log n\right) \).
\end{itemize}
Let
\(
    L=
    n\sum_{1\le s\le S} 
       (2n-2)^s.
\)
Let
\( r=\dim\operatorname{span}\{x_i-x_1:i\in[n]\} \)
denote the affine dimension of the terminal set. 
In the arithmetic-operation model, the preprocessing
time is
\( O\bigl(dn^2+mrL\bigr),\)
and the image of an arbitrary query point can be computed in
\(
    O\bigl(nd+nm\varepsilon^{-2}\bigr)
    =
    O\left(
        nd+\frac{n\varepsilon^{-6}}{S}\log n
      \right)
\)
arithmetic operations.  
\end{theorem}

\begin{corollary}\label{cor:main-result-real}
    Let \(X=\{x_1,\ldots,x_n\}\subseteq\mathbb{R}^d\) be a set of
distinct points,  and let
\(0<\varepsilon\le 1/2\).
There is a deterministic algorithm that constructs a map
\( F:\mathbb{R}^d\longrightarrow\mathbb{R}^{m} \)
with the following properties.
\begin{itemize}
    \item For every terminal \(x_i\in X\) and every query point
\(q\in\mathbb{R}^d\),
\[
    (1-\varepsilon)\norm{q-x_i}
    \le
    \norm{F(q)-F(x_i)}
    \le
    (1+\varepsilon)\norm{q-x_i}.
\]
   \item The target dimension satisfies \( m=
    O\left(\varepsilon^{-2}\log n\right) \).
\end{itemize}
The preprocessing
time is
\( O(dn^2)+n^{O(1/\varepsilon^2)},\)
and the image of an arbitrary query point can be computed in
\( 
    O\left(
        nd+\varepsilon^{-4}n\log n
      \right)
\)
arithmetic operations.  
\end{corollary}

For every fixed \(\varepsilon\),
the theorem gives the first  deterministic construction achieving the
optimal terminal-embedding dimension \(O(\varepsilon^{-2}\log n)\) and polynomial real operations.

Our next main result extends the real-arithmetic case to the finite-precision version, where the input coordinates are rational numbers represented in binary and
the cost of an arithmetic operation depends on the bit length of its
operands. 
Considering the representation length, we say a nonzero rational number \(\frac{p}{q}: gcd(p,q)=1\) has height at most \(B\), if \(|p|,q \le 2^B.\)
% We consider each coordinate of the data point has height at most \(B\), namely both numerator and denominator can be represented in \(B\) bits.
% For error tolerance \(\varepsilon\) and query point \(q\), they have height at most \(E\) and \(B_q\) respectively.

\begin{theorem}[Deterministic terminal embedding, finite bit version]
\label{thm:main-result-bit}
Let \(X=\{x_1,\ldots,x_n\}\subseteq\Q^d\) be a set of
distinct points, each coordinate with height at most \(B\), and let
\(0<\varepsilon\le 1/2\) with height at most \(B_\varepsilon\).  For every integer
\(S\) satisfying
\( 2\le S\le \left(\frac{\varepsilon}{12}\right)^{-2},\)
there is a deterministic algorithm that constructs a map
\( F:\Q^d\longrightarrow\Q^{m} \)
with the following properties.
\begin{itemize}
    \item For every terminal \(x_i\in X\) and every query point
\(q\in\Q^d\),
\[
    (1-\varepsilon)\norm{q-x_i}
    \le
    \norm{F(q)-F(x_i)}
    \le
    (1+\varepsilon)\norm{q-x_i}.
\]
   \item The target dimension satisfies \( m=
    O\left(\frac{\varepsilon^{-4}}{S}\log n\right) \).
\end{itemize}
In the bit-operation model, the preprocessing
time is
\( n^{O(S)}\operatorname{poly}(d,B,B_\varepsilon,1/\varepsilon)\)
and the image of an arbitrary query point with coordinate height at most \(B_q\) can be computed in
\(
    \operatorname{poly}(n,d,B,B_q,B_\varepsilon,1/\varepsilon)
\)
bit operations.  
\end{theorem}
\begin{corollary}\label{cor:main-result-bit}
     Let \(X=\{x_1,\ldots,x_n\}\subseteq\Q^d\) be a set of
distinct points, each coordinate with height at most \(B\),  and let
\(0<\varepsilon\le 1/2\) with height at most \(B_\varepsilon\).
There is a deterministic algorithm that constructs a map
\( F:\Q^d\longrightarrow\Q^{m} \)
with the following properties.
\begin{itemize}
    \item For every terminal \(x_i\in X\) and every query point
\(q\in\Q^d\),
\[
    (1-\varepsilon)\norm{q-x_i}
    \le
    \norm{F(q)-F(x_i)}
    \le
    (1+\varepsilon)\norm{q-x_i}.
\]
   \item The target dimension satisfies \( m=
    O\left(\varepsilon^{-2}\log n\right) \).
\end{itemize}
The preprocessing
time is
\(  n^{O(1/\varepsilon^2)}\operatorname{poly}(d,B,B_\varepsilon,1/\varepsilon),\)
and the image of an arbitrary query point with coordinate height at most \(B_q\) can be computed in
\( 
    \operatorname{poly}(n,d,B,B_q,B_\varepsilon,1/\varepsilon)
\)
bit operations.  
\end{corollary}

\subsection{Technical Overview}

The central difficulty is that the Narayanan--Nelson extension \cite{NN19} requires
a single linear map to control every point in several convex hulls,
whereas deterministic Johnson--Lindenstrauss constructions apply only
to a finite collection of prescribed vectors.  Our key idea is to
replace each infinite convex hull by a finite certificate
and to assign a vector-dependent distortion tolerance.  This
nonuniform allocation of tolerance is essential: imposing the strongest
tolerance at every scale would yield the suboptimal dimension
\(O(\varepsilon^{-4}\log n)\).  We first describe the finite certificate 
and then show how the
pessimistic-estimator framework of Dadush, Guzm\'an, and
Olver~\cite{DGO18} constructs a projection satisfying all the tests
deterministically. Afterwards we give the subgradient descent procedure to explicitly construct the required extension vector and finish the final construction of terminal embedding.

\paragraph{A finite certificate through empirical averages.}
For a finite set \(Y\subseteq B_2^d\),
we want a projection \(A\) which has \emph{additive convex-hull distortion at most \(\eta\)}
on \(Y\), namely  \(\big|\|Az\|-\|z\|\big|\le \eta \) for all \(z\in \operatorname{conv}(Y)\).
However, we cannot test every point in the convex hull, which contains infinite many points.  Instead, we
will carefully select a finite set of the vectors and smaller distortion tolerance than \(\eta\).
Intuitively, if we can guarantee that the projection \(A\) preserves the norm of a finite set of empirical averages of vectors in \(Y\), 
then it will also preserve the norm of every point in the convex hull.  
We can sample at most \(S\) vertices from \(Y\) and take their average to form a finite set of empirical averages.  
The number of samples \(S\) will be chosen no more than \(O(\varepsilon^{-2})\) for technical reasons.

For the choice of distortion tolerances, it is more convenient to work
with squared norms rather than norms themselves.  The squared-norm error
is a quadratic form, and its expectation under empirical sampling is easier to compute.  
For a positive integer \(s\), define
\[
    E_s(Y)
       =
       \left\{
          \frac{1}{s}\sum_{j=1}^s y_j:
          y_1,\ldots,y_s\in Y
       \right\},
    \qquad
    Q(z)=\norm{Az}^2-\norm z^2,
\]
where repetitions are allowed in the empirical average.  We assign a
common squared-norm distortion tolerance \(\delta_s\) to all vectors in
\(E_s(Y)\):
\[
    |Q(z)|\leq\delta_s\norm z^2
    \qquad
    \text{for every \(z\in E_s(Y)\) and \(1\leq s\leq S\)}
\]  

Fix \(x\in\operatorname{conv}(Y)\), and choose a random variable \(W\)
supported on \(Y\) such that \(\mathbb EW=x\).  If \(Z_s\) is the
average of \(s\) independent copies of \(W\), then
\begin{align*}
    \mathbb E Q(Z_s)
       =
       \left(1-\frac1s\right)Q(x)
       +\frac1s\mathbb E Q(W),\qquad
    \mathbb E\norm{Z_s}^2
       =
       \left(1-\frac1s\right)\norm{x}^2
       +\frac1s\mathbb E\norm W^2.
\end{align*}
Every realization of \(Z_s\) belongs to \(E_s(Y)\).  
Plug into $\E |Q(Z_s)| \leq \delta_s \E \norm{Z_s}^2 $ gives
\begin{equation}\label{eq:overview-master}
    |Q(x)|
       \leq
       \delta_s\norm{x}^2
       +\frac{\delta_s+\delta_1}{s-1},
    \qquad s\geq2.
\end{equation}

The two terms in~\eqref{eq:overview-master} explain the choice of
distortion tolerance. 
Write \(t=\norm{x}\).  If \(t\geq S^{-1/2}\), choose
\(s\approx t^{-2}\).  Since
\(
    \left|\norm{Ax}-t\right|
       =\frac{|Q(x)|}{\norm{Ax}+t},
\)
equation~\eqref{eq:overview-master} gives a norm error of order
\(
    \delta_s\left(t+\frac{1}{st}\right)
       \approx \frac{\delta_s}{\sqrt{s}}.
\)
Thus it suffices to take \(\delta_s=O(\eta\sqrt{s})\).
If \(t<S^{-1/2}\), we instead use the largest scale \(s=S\).  Since
\(
    \left|\norm{Ax}-t\right|^2\leq |Q(x)|,
\)
it is enough to ensure \(|Q(x)|=O(\eta^2)\), which follows from
\(\delta_S=O(\eta^2S)\).  These two requirements motivate the choice
\[
    \delta_s
       =\frac18\min\left\{
          \eta\sqrt{s},\eta^2S
       \right\},
    \qquad 1\leq s\leq S.
\]
Lemma~\ref{lem:certificate} formalizes this argument.

\paragraph{Fixing the projection deterministically.}
For convex hull with vertices \(Y_k=\pm \{\frac{x_i-x_k}{\|x_i-x_k\|}:i\ne k\}\),
we want a linear projection \(A\) has additive convex-hull distortion at most \(\eta\) on \(Y_k\) for all \(k\in[n]\). 
We will consider all of the \emph{empirical averages} \(E_s(Y_k)
       =
       \left\{
          \frac1s\sum_{j=1}^s y_j:
          y_j\in Y_k
       \right\},
       \) together with its corresponding distortion tolerance \(\delta_s\) for all \(s\in[S]\) and \(k\in[n]\).
After normalizing all the vectors,
this forms a list \(\mathcal L=\{(v_j,\delta_j):1\le j\le L\}\), \(L=n\sum_{s=1}^{S}(2n-2)^s.\)
It suffices to build a projection \(A\) such that \(\big| \|Av_j\|^2- 1 \big| \le \delta_j.\)

In particular, we can construct the projection matrix \(A\) of the form \(\Sigma/\sqrt m\) where \(\Sigma\in\{\pm1\}^{m\times d}\) is a sign matrix, \(d\) is 
the ambient dimension and \(m\) is the target dimension \(O(\frac{\eta^{-4}\log n}{S})\).
We also flatten the matrix \(\Sigma\) to get a \(m\times d\) dimension sign vector \(\sigma\).
Then we apply the Gaussian pessimistic-estimator framework
of~\cite{DGO18} to the list of vectors and its corresponding distortion tolerance. 
While the original framework is targeted for vectors with the same distortion tolerance in \cite{DGO18}, 
we extend it to handle vectors with different distortion tolerances.  
In particular, we define a potential function for a sign pattern \(\sigma\) according to each vector in the list, and then sum over all potentials.  
Namely for object \((v_j,\delta_j)\) in the list \(\mathcal L\), 
we define the potential function as
 \[\Psi_j^+(\sigma)
    =e^{-\lambda_j\delta_j}
     \E\exp\left(
       +\lambda_j g(\sigma)^\top B_{v_j}g(\sigma)
     \right),  \qquad
     \Psi_j^-(\sigma)
    =e^{-\lambda_j\delta_j}
     \E\exp\left(
       -\lambda_j g(\sigma)^\top B_{v_j}g(\sigma)
     \right).\]
And the total potential is \(\Phi(\sigma)=\sum_{j=1}^L\Psi_j^\pm(\sigma).\)
The parameter \(\lambda_j=\frac{m\delta_j}{2(1+\delta_j)}\le\frac m4.\)
\(B_{v_j}=I_m\otimes(v_jv_j^\top-\operatorname{diag}(v_j[1]^2,\dots,v_j[d]^2))\) here \(v_j[i]\) is the \(i\)-th coordinate.
\(g(\sigma)\) is the random vector that accords with the sign pattern \(\sigma\) and has independent standard Gaussian entries for unassigned signs.

The algorithm fixes the signs of the projection matrix entry by entry while ensuring that the total potential \(\Phi\) does not increase.  
Finally, we will obtain a complete assignment \(\sigma\) with \(\Phi(\sigma)<1\),
which guarantees that all vectors satisfy their distortion tolerances at the end of the process.

The construction relies on three properties of these potentials.
First, when no signs are assigned, the initial \(\Phi\)  is bounded by
\(\sum_{s=1}^S2n(2n-2)^s\exp(-m\delta_s^2/8)<\frac{1}{2}\).  Second, if a completed sign matrix
violates any distortion tolerance to a vector, then one of the two potentials associated with that vector is at least one.  Third, the next sign can always be fixed without
increasing the total potential.  Indeed, 
\(\E_{s\sim\mathcal N(0,1)}\Psi_j^\pm(\sigma,s)\ge \E_{s\sim U(\pm 1)}\Psi_j^\pm(\sigma,s)\), while the latter one we choose \(s\) to be \(\pm 1\) uniformly and the former one follows standard Gaussian distribution. Then it shows that
\(
    \frac{
       \Phi(\sigma,+1)+\Phi(\sigma,-1)
    }{2}
       \leq \Phi(\sigma),
\)
where \(\sigma\) denotes the current partial assignment.  Choosing the
better of the two signs and repeating this procedure produces a
complete sign matrix whose total potential remains below one.  Hence
every test is satisfied, namely \(\big|\|Av_j\|-1\big|\le \delta_j\).  The Gaussian variables are used only to
define and analyze the conditional potentials; the algorithm never
samples them.

It remains to evaluate the two candidate potentials efficiently.
Each potential factors over the \(m\) rows of the sign matrix.  Within
one row, the Gaussian precision matrix is a diagonal matrix minus a
rank-one matrix.  The matrix determinant lemma and the
Sherman--Morrison formula therefore reduce the corresponding Gaussian
integral to a constant number of scalar sums, products, and elementary
functions.  Lemma~\ref{lem:evaluation} shows that, after initialization,
these quantities can be updated in constant time for each affected
test and each candidate sign.

To remove the dependence of the signing procedure on the ambient
dimension, we will restrict the terminals to
\(
    E=\operatorname{span}\{x_i-x_1:i\in[n]\},
    r=\dim(E)\leq n-1.
\)
Let \(U\in\mathbb R^{d\times r}\) have orthonormal columns spanning
\(E\), and let \(A'\colon\mathbb R^r\to\mathbb R^m\) be the map
constructed by the signing procedure.  The corresponding map on the
original ambient space is
\(
    A=A'U^\top.
\)
Since the \(L\) test vectors now lie in \(\mathbb R^r\), the signing
stage takes \(O(mrL)\) arithmetic operations.  Including the
computation of the terminal span, the terminal coordinates, and the
terminal distances, the total preprocessing time is
\(
    O\bigl(dn^2+mrL\bigr).
\)
For the choice \(S=\Theta(\varepsilon^{-2})\), which yields the optimal
target dimension \(m=O(\varepsilon^{-2}\log n)\), we have
\(L=n^{O(\varepsilon^{-2})}\).  Thus the preprocessing time becomes
\(
    O(dn^2)+n^{O(\varepsilon^{-2})}.
\)

\paragraph{Computing the extension vector.}
Once $A$ is fixed, we construct the terminal embedding following the framework of~\cite{NN19}. For a query $q\notin X$, choose a terminal
$x_k$ such that \(\|q-x_k\|\) is the smallest, breaking the ties by choosing the smallest index, put $\rho=\|q-x_k\|$ and $u=(q-x_k)/\rho$, and write
$v_i=(x_i-x_k)/\|x_i-x_k\|$. The convex-hull guarantee implies
\begin{align}\label{eq:corelation-guarantee}
    \min_{\|w\|\le1}\max_{i\ne k}
       |\langle w,Av_i\rangle-\langle u,v_i\rangle|\le\eta.
\end{align}
This is a feasible convex optimization problem, as already observed
in~\cite{NN19}. 
And the final construction is as below:
\begin{align}\label{eq:terminal-embedding-construction}
    F(x_i)=(Ax_i,0), \qquad
 F(q)=\bigl(Ax_k+\rho w,\ \rho\sqrt{1-\|w\|^2}\bigr).
\end{align}

While Narayanan and Nelson~\cite{NN19} prove the existence of vector \(w_*\) satisfying \eqref{eq:corelation-guarantee},
we explicitly construct the vector \(w\) such that \(\max_{i\ne k}
|\langle w,Av_i\rangle-\langle u,v_i\rangle|\le 2\eta\) by a projected subgradient descent procedure. Starting from \(w_0=\mathbf 0\), in iteration \(t\) we find the index \(i_t\) such that \(|\langle w_t,Av_{i_t}\rangle-\langle u,v_{i_t}\rangle| \) is the largest, and then  follow the subgradient direction \(g_t=\operatorname{sign}(\langle w_t,Av_{i_t}\rangle-\langle u,v_{i_t}\rangle)Av_{i_t} \) taking a small step and update the vector.
 A usual subgradient step would
replace \(w_{t+1}\) by \(w_t-hg_t\), where \(h=\Theta(\eta)\).  This point,
however, need not remain in the unit ball.  We therefore use the
projected update
\(
    w_{t+1}=\operatorname{proj}(w_t-hg_t),
\)
where the Euclidean projection onto the unit ball is
\(
    \operatorname{proj}(v)=\frac{v}{\max\{1,\norm v\}}.
\)

Here, the \emph{subgradient} \(g_t\) at \(w_t\) means \(f(v)-f(w_t)\ge \ip{v-w_t}{g_t}\). While \(w_*\) is in the unit ball, so the image under \(\operatorname{proj}\) is itself. Using nonexpansive property, namely \(\|\operatorname{proj}(u)-\operatorname{proj}(v)\|\le \|u-v\|\),
we will take \(u,v\) here to be \(w_{t}-hg_t\) and \(w_*\) respectively, extending the terms combining with subgradient property, we will develop the inequality \(\norm{w_{t+1}-w_*}^2 \le \norm{w_t-w_*}^2
    +4h^2
    -2h\bigl(f(w_t)-f(w_*)\bigr)
\). Thus we choose iteration rounds to be \(T=\Theta(\eta^{-2})\),
the minimum \(\min_{0\leq t<T}f(w_t)
       \leq
       f(w_*)+\frac{1}{2hT}+2h <2\eta.\)

All terminal-to-terminal distances
\(\norm{x_i-x_k}\) and terminal images \(A(x_i-x_1)\) are stored during
preprocessing.  At query time, we compute \(\norm{q-x_i}\) for every
terminal and select a closest terminal \(x_k\) in \(O(nd)\) time.  The
required inner product can then be recovered from
\(\left\langle \frac {q-x_k}{\norm{q-x_k}},\frac {x_i-x_k}{\norm{x_i-x_k}}\right\rangle
=\frac {\norm{q-x_k}^2+\norm{x_i-x_k}^2-\norm{q-x_i}^2}{2\norm{q-x_k}\norm{x_i-x_k}}
\), using only the computed
query-to-terminal distances and the stored terminal-to-terminal
distances.  Similarly, the projected directions are obtained from
\( \frac {A(x_i-x_k)}{\norm{x_i-x_k}}
=\frac{A(x_i-x_1)-A(x_k-x_1)}{\norm{x_i-x_k}}\), using the stored terminal images.  Each projected subgradient iteration therefore takes
\(O(nm)\) time, and the total query time is
\(O(nd+nm\eta^{-2})\).

As observed in~\cite{NN19}, the extension vector can alternatively be
computed in polynomial time by formulating~\eqref{eq:corelation-guarantee}
as a semidefinite program, following~\cite{MMMR18}.  This approach,
however, gives only a generic polynomial-time guarantee.  Our subgradient descent procedure gives an explicit algorithm and a concrete running-time bound.

\paragraph{Finite precision.} 

In the finite bit implementation, the underlying idea is relatively direct. We replace the normalized subtractions of terminals by sufficiently accurate rational approximations and carry out the construction of linear projection \(A\) using these rational vectors. The potential functions can be evaluated to sufficiently
high precision, allowing the signing procedure to produce a projection with small distortion on the convex hulls generated by the rational vectors. Since the rational and exact generating vectors are close, the corresponding convex-hull distortion guarantees differ by only a small additive error. The query procedure is handled similarly: projected subgradient descent is performed using rational approximations, while each projection and iterate is computed with sufficient accuracy to preserve the final terminal-distance guarantee.
For the terminal embedding construction, we first develop an intermediate version the same as \eqref{eq:terminal-embedding-construction}. For query vector \(q\notin X\), the square of minimum distance \(\min_{k} \|q-x_k\|^2\) is positive and can be represented with polynomial input length, thus we can use rational number to approximate \eqref{eq:terminal-embedding-construction} with a few more bits.

\subsection{Organization}
Section~2 gives the preliminary. Section~3
develops the finite empirical-average tests that certify
additive norm preservation on an entire convex hull.  Section~4 gives
the deterministic signing argument used to construct a projection
matrix satisfying all these tests simultaneously.  Section~5 illustrates an explicit projected subgradient algorithm for evaluating the extension at a query point. Section~6 combines these together,
establishing the terminal embedding construction.
% first by constructing projection matrix, choosing the right sign pattern and converting convex-hull
% norm preservation into correlation preservation, and then applying the
% subgradient algorithm for evaluating the extension.
Analysis of preprocessing and query-time
bounds and tradeoff governed by the maximum sample size
parameter are also mentioned in this section. 
While the sections above talk about terminal embedding in real arithmetic model,
section~7 gives a finite bit version of the terminal embedding.
 
\section{Preliminary} 

\paragraph{Some notations}  For a positive integer $n$, write $[n]=\{1,\ldots,n\}$. All norms without a different subscript are Euclidean, for vector $v\in \R^n, \|v\|=\sqrt{\sum_{i=1}^n v_i^2}$.
For matrix $A\in \R^{m\times n}$, we use $\|A\|_{\op}$ to denote the spectral norm, which is $\max_{v\in \R^n\setminus {\mathbf 0}}\frac{\|Av\|}{\|v\|}$. The Frobenius norm $\|A\|_F=\sqrt{\sum_{i,j}a_{i,j}^2}$. We write $B_2^d=\{z\in\R^d:\norm z\le1\}$ and $S^{d-1}=\{z\in\R^d:\norm z=1\}$. Logarithms are natural. Repetitions are allowed when taking an empirical average. For a nonzero rational number \(\frac pq,gcd(p,q)=1\), its height is \(\opht(\frac pq)=\max\{\lceil\log |p|\rceil,\lceil\log |q|\rceil\)\}. 
For zero, we can set \(\opht(0)=1.\)
We say a vector has height at most \(H\) if each coordinate of it has height at most \(H\).
% For a positive integer \(H\), the set \(\Q_H\) is defined as \(\Q_H=\{\frac pq: \opht(\frac pq)\le H\}.\)

We state some simple lemmas that will be used for multiple times in this work, including their proofs for completeness.
\begin{lemma}[Log-determinant identity]\label{fact:log-det}
For every positive-definite matrix $M$,
\[
    \log\det M=\tr(\log M).
\]
\end{lemma}
\begin{proof}
Since $M$ is positive definite, it admits an orthogonal diagonalization
\[
    M=U\diag(\mu_1,\ldots,\mu_n)U^\top,
    \qquad \mu_i>0.
\]
Therefore, $\log M =U\diag(\log\mu_1,\ldots,\log\mu_n)U^\top$ and
\begin{align*}
\log\det M
=\log\left(\prod_{i=1}^n\mu_i\right) 
=\sum_{i=1}^n\log\mu_i
=\tr(\log M).
\end{align*} 
\end{proof}

\begin{lemma}[Trace-power bound]\label{fact:trace-power}
For every symmetric matrix $B$ and every integer $k\ge2$,
\[
    \big|\tr(B^k)\big|
    \le \norm{B}_F^2\norm{B}_{\op}^{k-2}.
\]
\end{lemma}

\begin{proof}
Since $B$ is symmetric, there exists an orthogonal matrix $P$ such that
\[
    B=P\diag(b_1,\ldots,b_n)P^\top.
\]
Consequently,
\begin{align*}
\big|\tr(B^k)\big|
=\left|\sum_{i=1}^n b_i^k\right|
\le \sum_{i=1}^n |b_i|^k
\le \left(\max_{1\le i\le n}|b_i|\right)^{k-2}
    \sum_{i=1}^n b_i^2
=\norm{B}_{\op}^{k-2}\tr(BB^\top)
=\norm{B}_{\op}^{k-2}\norm{B}_F^2.
\end{align*}
\end{proof}

\begin{lemma}[Gaussian integral]\label{fact:gaussian-int}
 $ (2\pi)^{-q/2} \int_{\R^{q}}  \exp\left(-\frac12z^\top Kz+b^\top z\right)\,dz=\exp(\frac 12 b^\top K^{-1}b) \det(K)^{-\frac 12}$
\end{lemma}
\begin{proof}
    \begin{align*}
    (2\pi)^{-q/2} &\int_{\R^{q}}  \exp\left(-\frac12z^\top Kz+b^\top z\right)\,dz = (2\pi)^{-q/2} \int_{\R^{q}}  \exp\left(-\frac12(z-K^{-1}b)^\top K(z-K^{-1}b)+\frac 12 b^\top K^{-1}b\right)\,dz \\ &=\exp(\frac 12 b^\top K^{-1}b) \det(K)^{-\frac 12}\cdot \frac{1}{(2\pi)^{q/2} \sqrt{\det( K^{-1})}} \int_{\R^{q}}  \exp\left(-\frac12(z-K^{-1}b)^\top K(z-K^{-1}b)\right)\,dz \\ &=\exp(\frac 12 b^\top K^{-1}b) \det(K)^{-\frac 12}
\end{align*} 
\end{proof}

\begin{lemma}[Matrix determinant lemma]
\label{fact:matrix-determinant-lemma}
Let \(M\in\mathbb{R}^{n\times n}\) be invertible, and let
\(u,v\in\mathbb{R}^n\).  Then
\[
    \det(M+uv^\top)
      =
      \det(M)\left(1+v^\top M^{-1}u\right).
\]
\end{lemma}

\begin{proof}
We first verify the identity
\begin{equation}\label{eq:rank-one-identity}
    \det(I+ab^\top)=1+b^\top a
\end{equation}
for arbitrary \(a,b\in\mathbb{R}^n\).  The \(i\)-th column of
\(I+ab^\top\) is
\(
    e_i+b_i a,
\)
where \(e_i\) is the \(i\)-th standard basis vector.  By the
multilinearity of the determinant,
\(
    \det(I+ab^\top)
      =
      \det(e_1+b_1a,\ldots,e_n+b_na).
\)
The term in which no column \(e_i\) is replaced by \(b_i a\) equals
\(\det(I)=1\).  Every term in which at least two columns are replaced
by scalar multiples of \(a\) vanishes, because it contains two
linearly dependent columns.  Therefore, only the terms containing
exactly one copy of \(a\) remain:
\begin{align*}
    \det(I+ab^\top)
      =
      1+
      \sum_{i=1}^n
      b_i
      \det(e_1,\ldots,e_{i-1},a,e_{i+1},\ldots,e_n)
      =
      1+\sum_{i=1}^n b_i a_i
      =
      1+b^\top a.
\end{align*}
This proves \eqref{eq:rank-one-identity}.

We now factor \(M\) from \(M+uv^\top\):
\(
    M+uv^\top
      =
      M\left(I+M^{-1}uv^\top\right).
\)
Applying \eqref{eq:rank-one-identity} with
\(
    a=M^{-1}u,
    b=v,
\)
we obtain
\begin{align*}
    \det(M+uv^\top)
      =
      \det(M)
      \det\left(I+M^{-1}uv^\top\right)
      =
      \det(M)
      \left(1+v^\top M^{-1}u\right).
\end{align*}
\end{proof}

\begin{fact}[Sherman--Morrison formula]
\label{fact:sherman-morrison}
Let \(M\in\mathbb{R}^{n\times n}\) be invertible, and let
\(u,v\in\mathbb{R}^n\).  If
\(
    1+v^\top M^{-1}u\neq0,
\)
then \(M+uv^\top\) is invertible and
\[
    (M+uv^\top)^{-1}
      =
      M^{-1}
      -
      \frac{
         M^{-1}uv^\top M^{-1}
      }{
         1+v^\top M^{-1}u
      }.
\]
\end{fact}
 
\begin{lemma}[Non-expansiveness of projection]
\label{lem:proj_non_expansive}
Let $\mathcal{H}$ be a real Euclidean space equipped with standard inner product $\langle \cdot, \cdot \rangle$ and induced norm $\|x\| = \sqrt{\langle x, x \rangle}$. Let $B = \{x \in \mathcal{H} : \|x\| \le 1\}$ denote the closed unit ball. Define the projection mapping $\operatorname{proj}: \mathcal{H} \to B$ by
\[
\operatorname{proj}(x) = \begin{cases}
x, & \text{if } \|x\| \le 1, \\
\frac{x}{\|x\|}, & \text{if } \|x\| > 1.
\end{cases}
\]
Then for any $x, y \in \mathcal{H}$,
\[
\|\operatorname{proj}(x) - \operatorname{proj}(y)\| \le \|x - y\|.
\]
\end{lemma}

\begin{proof}
Without loss of generality, represent $x$ and $y$ in polar form as $x = r_1 u$ and $y = r_2 v$, where $r_1 = \|x\| \ge 0$, $r_2 = \|y\| \ge 0$, and $u, v \in \mathcal{H}$ are unit vectors (or arbitrary if $r_i = 0$).

Define $\tilde{r}_1 = \min(1, r_1)$ and $\tilde{r}_2 = \min(1, r_2)$. Then:
$\operatorname{proj}(x) = \tilde{r}_1 u,  \operatorname{proj}(y) = \tilde{r}_2 v.$
Expanding the squared norms:
\begin{align*}
\|x - y\|^2 &= r_1^2 + r_2^2 - 2 r_1 r_2 \langle u, v \rangle, \\
\|\operatorname{proj}(x) - \operatorname{proj}(y)\|^2 &= \tilde{r}_1^2 + \tilde{r}_2^2 - 2 \tilde{r}_1 \tilde{r}_2 \langle u, v \rangle.
\end{align*}
Taking the difference between the two quantities:
\[
\|x - y\|^2 - \|\operatorname{proj}(x) - \operatorname{proj}(y)\|^2 = (r_1^2 - \tilde{r}_1^2) + (r_2^2 - \tilde{r}_2^2) - 2(r_1 r_2 - \tilde{r}_1 \tilde{r}_2)\langle u, v \rangle.
\]
Notice that $r_1 \ge \tilde{r}_1 \ge 0$ and $r_2 \ge \tilde{r}_2 \ge 0$, which ensures $r_1 r_2 - \tilde{r}_1 \tilde{r}_2 \ge 0$. Since $\langle u, v \rangle \le 1$, we obtain:
\[
-2(r_1 r_2 - \tilde{r}_1 \tilde{r}_2)\langle u, v \rangle \ge -2(r_1 r_2 - \tilde{r}_1 \tilde{r}_2).
\]
Consequently,
\begin{align*}
\|x - y\|^2 - \|\operatorname{proj}(x) - \operatorname{proj}(y)\|^2 &\ge (r_1^2 - \tilde{r}_1^2) + (r_2^2 - \tilde{r}_2^2) - 2(r_1 r_2 - \tilde{r}_1 \tilde{r}_2) \\
&= (r_1 - r_2)^2 - (\tilde{r}_1 - \tilde{r}_2)^2.
\end{align*}
Since the scalar mapping $f(r) = \min(1, r)$ is $1$-Lipschitz on $[0, \infty)$, we have:
\[
|\tilde{r}_1 - \tilde{r}_2| \le |r_1 - r_2| \implies (\tilde{r}_1 - \tilde{r}_2)^2 \le (r_1 - r_2)^2.
\] 
\end{proof}

\section{Finite tests for convex hull}
In this section, we will illustrate a convex hull low distortion property testing method given a linear map and finite points in Euclidean space.
First, we review the concept of convex-hull distortion which is defined in \cite{NN19}.
Let $ B_2^d$ denote the unit ball of the $d$-dimensional Euclidean (i.e. $2$-norm) space.
\begin{definition}[Additive convex-hull distortion]
For a finite set $Y\subseteq B_2^d$, a linear map $A:\R^d\to\R^m$ has additive convex-hull distortion at most $\eta$ on $Y$ if
\[
 \big|\norm{Az}-\norm z\big|\le\eta \text{ for any } z\in\conv(Y).
\]
Here $\conv(Y)$ is the set of convex combinations of points of $Y$.
\end{definition}

The low-distortion property requires that, for each point in the convex hull, the norm after mapping is not significantly different from its original norm. We show that this can be achieved by testing a carefully chosen finite collection of empirical averages of the generating points, with tolerances depending on the sample size; an elementary second-moment identity then shows that passing these tests implies norm preservation throughout the entire convex hull. In detail, we have the following lemma, which gives a sufficient condition.

\begin{lemma}[Empirical-average certificate]\label{lem:certificate}
Let $Y\subset B_2^d$ be finite, let $0<\eta\le1/2$, and let  $2\le S\le\eta^{-2}$. For positive integer \(s\) put
\[
 E_s(Y)=\left\{\frac1s\sum_{j=1}^s y_j:y_j\in Y\right\},
 \qquad \delta_s=\frac18\min\{\eta\sqrt s,\eta^2S\}.
\]
Suppose that a linear map $A:\R^d\to\R^m$ satisfies
\begin{equation}\label{eq:tests}
 \left|\norm{Az}^2-\norm z^2\right|\le\delta_s\norm z^2
 \text{ for all } z\in E_s(Y)\text{ and } 1\le s\le S.
\end{equation}
Then $A$ has additive convex-hull distortion less than $\eta$ on $Y$.
\end{lemma}

\begin{proof}
Write $Q(z)=\norm{Az}^2-\norm z^2$. Fix $x\in\conv(Y)$. Suppose $|Y|=n$ and $x=\sum_{i=1}^n p_iY_i$ where $p_i\ge 0$ and $\sum_{i=1}^n p_i= 1$.
Choose a random variable $W$ supported on $Y$ with $\E W=x$.
This is actually the distribution $(p_1\,\dots, p_n)$ on $Y_1,\dots,Y_n$. Set $t=\norm x\le1$ and $\nu=\E\norm W^2\le1$. If $W_1,\ldots,W_s$ are independent copies of $W$ and $Z_s=s^{-1}\sum_jW_j$, then
\begin{align}
\mathbb{E}\norm{Z_s}_2^2
&= \frac{1}{s^2}\mathbb{E}\left[
    \sum_{i=1}^s \norm{W_i}_2^2
    + \sum_{i\neq j}\langle W_i,W_j\rangle
  \right] \notag\\
&= \frac{1}{s}\mathbb{E}\norm{W}_2^2
  + \frac{s-1}{s}\norm{\mathbb{E}W}_2^2 \notag\\
&= \frac{\nu}{s}
  + \left(1-\frac{1}{s}\right)t^2 ,
\label{eq:moment-norm}\\[1ex]
\mathbb{E}Q(Z_s)
&= \frac{1}{s^2}\mathbb{E}\left[
    \norm{A\sum_{i=1}^s W_i}_2^2
    - \norm{\sum_{i=1}^s W_i}_2^2
  \right] \notag\\
&= \frac{1}{s^2}\mathbb{E}\Bigg[
    \sum_{i=1}^s
    \left(
      \norm{AW_i}_2^2-\norm{W_i}_2^2
    \right) 
    + \sum_{i\neq j}
    \left(
      \langle AW_i,AW_j\rangle
      - \langle W_i,W_j\rangle
    \right)
  \Bigg] \notag\\
&= \frac{1}{s}\mathbb{E}Q(W)
  + \left(1-\frac{1}{s}\right)Q(x).
\label{eq:moment-Q}
\end{align}
Consider $s=1$, we have $\forall y\in Y,\left|\norm{Ay}^2-\norm y^2 \right|\leq \delta_1 \norm y^2$.
Hence
\begin{align}\label{exp_QW}
|\E Q(W)|\leq \E |Q(W)| = \sum_{i=1}^n p_i \left|\norm{Ay_i}^2-\norm {y_i}^2 \right| \le \delta_1 \sum_{i=1}^n p_i\norm{y_i}^2 =\delta_1\nu
\end{align} 
Applying \eqref{eq:tests}, taking expectation on $Z_s$, we have $\E |Q(Z_s)| \leq \delta_s \E \norm{Z_s}^2 $.
For $s\ge 2$, plugging \eqref{eq:moment-norm} \eqref{eq:moment-Q} \eqref{exp_QW}, we obtain $|(1-\frac{1}{s})Q(x)|\leq |\frac{1}{s}\E Q(W)|+\delta_s\left( \frac{\nu}{s}  + (1-\frac{1}{s})t^2\right)$.
This implies
\begin{equation}\label{eq:master}
 |Q(x)|\le\delta_s t^2+\frac{\delta_s+\delta_1}{s-1},
\end{equation}
by rearranging and using $\nu\le 1$.

If $t \ge S^{-1/2}$, choose the smallest integer $s\ge\max\{2,t^{-2}\}$. Then $s\le S$, $\sqrt s\le2/t$, and $\frac1{\sqrt s-1}\le\frac4{\sqrt s}\le4t$.
Since $\delta_s\le\eta\sqrt s/8$ and $\delta_1\le\eta/8$, \eqref{eq:master} implies
\[
 |Q(x)|\le\frac\eta8\left(\sqrt s\,t^2+\frac1{\sqrt s-1}\right)
 \le\frac34\eta t.
\]
Recall that $Q(z)$ is defined to be $\norm{Az}^2-\norm z^2$. Consequently $|\norm{Ax}-\norm x|=|Q(x)|/(\norm{Ax}+t)\le3\eta/4$.

If $t<S^{-1/2}$, take $s=S$ in (\ref{eq:master}). Notice that $\delta_S=\eta^2S/8$ and $\delta_1\le\delta_S$ by their definitions.
So by (\ref{eq:master}), we have
\[
 |Q(x)|\le\frac{\eta^2}8+\frac{\eta^2S}{4(S-1)}\le\frac58\eta^2.
\]
For nonnegative $a,b$, it is easy to check that $(a-b)^2\le|a^2-b^2|$. Again recall that $Q(z)$ is defined to be $\norm{Az}^2-\norm z^2$. Therefore $|\norm{Ax}-\norm x|\le \sqrt{|Q(x)|} \le\sqrt{5/8}\,\eta<\eta$ in this case as well.
\end{proof}

\section{Determine the sign matrix of projection}
In this section we aim to compute the projection matrix (from $d$-dimension to $m$-dimension) deterministically instead of random sampling. 
We want that the norm of some fixed points does not change much after projection. In detail, given a set of vectors \(v_j\) on the $d-1$-dimension unit sphere (denoted as $S^{d-1}$) and distortion tolerance \(\delta_j\), we want to compute the linear projection that can simultaneously preserve the square norms within the corresponding (different) tolerances.

\begin{lemma}[Deterministic signing]\label{lem:signing}
Let $\{(v_j,\delta_j)\}_{j=1}^L$ be a set with $v_j\in S^{d-1}$ and $0<\delta_j\le1$. 
Let $m\in \mathbb{N}$.
If
\begin{equation}\label{eq:initial-budget}
 \sum_{j=1}^L2\exp(-m\delta_j^2/8)<\frac12,
\end{equation}
then one can deterministically construct $A\in\{\pm m^{-1/2}\}^{m\times d}$ such that
\begin{align}\label{eq:tolerance restriction}
    \big|\norm{Av_j}^2-1\big|<\delta_j\quad(j\in[L]).
\end{align}
The construction takes $O(mdL)$ arithmetic operations.
% where $V=\{v_j\}_{j=1}^L$ and $\NNZ(V)$ is the number of nonzero coordinates of all vectors. Since $\operatorname{NNZ}(V)\leq dL$, the running time is always
% bounded by $O(mdL)$.
\end{lemma}

We now follow the framework of \cite{DGO18}.
We first give the existence proof of such a sign pattern with analysis on the value of potential function, and then decide the exact sign row by row and entry by entry.
%We will use techniques and notions from \cite{DGO18}.
\begin{lemma}[Existence of a sign pattern]\label{lem:existence}
    Let $\{(v_j,\delta_j)\}_{j=1}^L$ be a set with $v_j$ in the unit sphere $ S^{d-1}$ and $0<\delta_j\le1$. 
    Let $m\in \mathbb{N}$.
    If
\(
 \sum_{j=1}^L2\exp(-m\delta_j^2/8)<\frac12,
\)
then there exists $A\in\{\pm m^{-1/2}\}^{m\times d}$ such that
\(
    \big|\norm{Av_j}^2-1\big|<\delta_j
\)
holds for every \(j\in[L].\)
\end{lemma}

\begin{proof}[Proof of existence]\label{proof:existence}
Write
\(
    A_{\ell, q}=\frac{\sigma_{\ell ,q}}{\sqrt m}
    \text{ where } \sigma_{\ell , q}\in\{\pm1\},
\)
and collect the $md$ signs canonically into a vector $\sigma\in\{\pm1\}^{md}$, ordered row by row. For each $v\in S^{d-1}$, define the symmetric $md\times md$ matrix
\(
    B_v=\frac1m I_m\otimes
    \bigl(vv^\top-\diag(v_1^2,\ldots,v_d^2)\bigr),
\)
where $\diag(v_1^2, \ldots, v_d^2)$ is the diagonal matrix whose diagonal is $(v_1^2,\ldots,v_d^2)$.
Because $\norm{v}=1$ and every coordinate of $\sigma$ has square one, we have
\begin{equation}
\label{eq:extra1}
    \sigma^\top B_v\sigma
    =\frac1m\sum_{\ell=1}^m
      \left[
        \left(\sum_{q=1}^d\sigma_{\ell , q}v_q\right)^2
        -\sum_{q=1}^d v_q^2
      \right] 
    =\norm{Av}^2-1.
\end{equation}
The matrix $B_v$ has zero diagonal, and therefore $\tr(B_v)=0$. Moreover,
\(
    \norm{B_v}_F^2
    =\frac1m\sum_{p\ne q}v_p^2v_q^2
    \le \frac1m\left(\sum_{q=1}^d v_q^2\right)^2
    =\frac1m.
\)
Both $vv^\top$ and $\diag(v_1^2,\ldots,v_d^2)$ lie between $0$ and $I_d$ in the positive-semidefinite order. Hence
\(
    \norm{vv^\top-\diag(v_1^2,\ldots,v_d^2)}_{\op}\le1,
\)
and consequently
\begin{equation}\label{eq:B-bounds}
    \tr(B_v)=0,
    \qquad
    \norm{B_v}_{\op}\le\frac1m,
    \qquad
    \norm{B_v}_F^2\le\frac1m.
\end{equation}
For the every $j\in [L]$, 
choose
\(
    \lambda_j=\frac{m\delta_j}{2(1+\delta_j)}\le\frac m4.
\)
For simplicity of description, now we slightly abuse the notation $\sigma$ to let it also denote partial assignment i.e. $\sigma$ can be thought of as a vector (or an ordered set) of a length $i$ over $\{1, -1\}$, $i \le md$.
For a partial assignment $\sigma$, let $g(\sigma)$ be a random vector over $\mathbb{R}^{md}$ which agrees with $\sigma$ at the coordinates which in $\sigma$ have assigned $1$ or $-1$, and have independent standard Gaussian entries at all remaining coordinates. Following the construction of \cite{DGO18}, define two nonnegative potentials
\begin{equation}\label{eq:potentials}
    \Psi_j^+(\sigma)
    =e^{-\lambda_j\delta_j}
     \E\exp\left(
       +\lambda_j g(\sigma)^\top B_{v_j}g(\sigma)
     \right),  \qquad
     \Psi_j^-(\sigma)
    =e^{-\lambda_j\delta_j}
     \E\exp\left(
       -\lambda_j g(\sigma)^\top B_{v_j}g(\sigma)
     \right).
\end{equation}
\begin{claim}[Potential function]\label{claim:potential func}
    If there is a complete sign pattern \(\sigma \in \{1, -1\}^{md}\) and \(\Psi_j^+(\sigma)+\Psi_j^-(\sigma)<1\), then 
     we have \(\big|\norm{Av_j}^2-1\big|<\delta_j\) where \(A_{lq}=\sigma_{lq}/\sqrt m\). 
\end{claim}
\begin{proof}
    For a complete assignment, $g(\sigma)=\sigma$. If
$\sigma^\top B_{v_j}\sigma\ge\delta_j$,
then $\Psi_j^+(\sigma)\ge1$; if 
$\sigma^\top B_{v_j}\sigma\le-\delta_j$, 
then $\Psi_j^-(\sigma)\geq1$. Thus, if
$\Psi_j^+(\sigma)+\Psi_j^-(\sigma)<1$, neither violation can occur.
By \eqref{eq:extra1}, the current sign pattern satisfies
\eqref{eq:tolerance restriction}.
\end{proof}
We mention that the expectations in \eqref{eq:potentials} are taken only over the unassigned coordinates. The Gaussian variables serve only to define the potentials; the construction itself never samples them. 
Now it suffices to show that there is a complete sign pattern with potentials small enough.
We show the initial potentials are small enough, and afterwards there is a way to attain an assignment entry by entry such that the potentials are always small enough.

\begin{claim}[Initial potential]\label{claim:initial potential}
    Define the total potential
\(
    \Phi(\sigma)
    =\sum_{j=1}^L
      \bigl(\Psi_j^+(\sigma)+\Psi_j^-(\sigma)\bigr).
\) If \eqref{eq:initial-budget} holds, then \(\Phi(\varnothing)<\frac 12\), where $g(\varnothing)\sim\mathcal N(0,I_{md})$.
\end{claim}
\begin{proof} 
For the empty assignment, $g(\varnothing)\sim\mathcal N(0,I_{md})$. By \eqref{eq:B-bounds} and the choice of \(\lambda_j\),
\(
    2\lambda_j\norm{B_{v_j}}_{\op}<1,
\)
so $I\mp2\lambda_jB_{v_j}$ is positive definite. 
We use the following standard identity for quadratic forms of Gaussian variables,
which also appears as Equation (3.2) in \cite{DGO18}:
\begin{equation}\label{eq:gaussian-determinant}
    \E\exp\left(
      \pm\lambda_j g(\varnothing)^\top B_{v_j}g(\varnothing)
    \right)
    =\det(I\mp2\lambda_jB_{v_j})^{-1/2}.
\end{equation}
For every positive-definite matrix $M$, by Lemma~\ref{fact:log-det}
$\log\det M=\tr(\log M)$.
Since $2\lambda_j\norm{B_{v_j}}_{\op}<1$, the Taylor expansion of the matrix logarithm is valid. Therefore, we obtain the following identity:
\begin{equation}
    \log\E\exp\left(
      \pm\lambda_j g(\varnothing)^\top B_{v_j}g(\varnothing)
    \right) 
    =-\frac12\tr\log(I\mp2\lambda_jB_{v_j})  
    =\frac12\sum_{k=1}^{\infty}
      \frac{(\pm2\lambda_j)^k}{k}\tr(B_{v_j}^k).
      \label{eq:trace-log-expansion}
\end{equation}
The $k=1$ term vanishes because $\tr(B_{v_j})=0$. For any symmetric matrix $B$ and $k\ge2$, by lemma~\ref{fact:trace-power},
\begin{equation}\label{eq:trace-power-bound}
    |\tr(B^k)|
    \le \norm{B}_F^2\norm{B}_{\op}^{k-2}.
\end{equation}
Combining \eqref{eq:B-bounds}, \eqref{eq:trace-log-expansion}, and \eqref{eq:trace-power-bound}, we obtain
\begin{align*}
    \log\E\exp\left(
      \pm\lambda_j g(\varnothing)^\top B_{v_j}g(\varnothing)
    \right) 
     \le
      \sum_{k=2}^{\infty}
      \frac{(2\lambda_j)^k}{2k}m^{-(k-1)} 
    % &=\frac m2\sum_{k=2}^{\infty}
    %   \frac{(2\lambda_j/m)^k}{k} \\
    =-\lambda_j-\frac m2
      \log\left(1-\frac{2\lambda_j}{m}\right).
\end{align*}
Including the prefactor $e^{-\lambda_j\delta_j}$ from \eqref{eq:potentials} and plugging the chosen value of $\lambda_j$ gives
\begin{align*}
    \log\Psi_j^\pm(\varnothing)
    \le-\lambda_j\delta_j-\lambda_j
      -\frac m2\log\left(1-\frac{2\lambda_j}{m}\right)
    =-\frac m2\bigl(\delta_j-\log(1+\delta_j)\bigr).
\end{align*}
For $0\le\delta\le1$, we have \(\delta-\log(1+\delta)\ge\frac{\delta^2}{4}.\)
% \begin{equation}\label{eq:delta-log-bound}
%     \delta-\log(1+\delta)\ge\frac{\delta^2}{4}.
% \end{equation}
% To verify this, subtract $\delta^2/4$ from the left-hand side. The resulting function is zero at $\delta=0$ and has derivative
% \[
%     \frac{\delta(1-\delta)}{2(1+\delta)}\ge0.
% \]
Consequently, we obtain the upper bound for the potential function:
\begin{equation}\label{eq:initial-event-bound}
    \Psi_j^\pm(\varnothing)\le e^{-m\delta_j^2/8}.
\end{equation}
By \eqref{eq:initial-budget} and \eqref{eq:initial-event-bound},
\begin{equation}\label{eq:initial-total-potential}
    \Phi(\varnothing)
    \le\sum_{j=1}^L2e^{-m\delta_j^2/8}
    <\frac12.
\end{equation}
\end{proof}

We now fix the signs one by one. Let \(G\) denote the Gaussian variable corresponding to the next unassigned coordinate of \(g(\sigma)\), and let $h$ collect all remaining random variables. Fix an index $j\in[L]$ which corresponds to the object \((v_j,\delta_j)\) in the list, and fix one of its two potentials. Writing $t=\pm\lambda_j$, the zero diagonal of $B_{v_j}$ implies that, after conditioning on $h$, the exponent in the potentials can be expressed as an affine function in $G$:
\begin{equation}\label{eq:affine-coordinate}
    t\,g(\sigma)^\top B_{v_j}g(\sigma)
    =C(h)+a(h)G,
\end{equation}
where $C(h)$ and $a(h)$ are some functions of $h$.
There is no $G^2$ term here because the corresponding diagonal entry of $B_{v_j}$ is zero. Since $G\sim\mathcal N(0,1)$,
\(
    \E_G e^{aG}=e^{a^2/2}.
\)
It follows that
\(
    \Psi_j^\pm(\sigma)
    =e^{-\lambda_j\delta_j}
      \E_h\left[e^{C(h)}e^{a(h)^2/2}\right].
\)
If the next coordinate is fixed to $+1$ or $-1$, respectively, then
\[
    \Psi_j^\pm(\sigma,+1)
    =e^{-\lambda_j\delta_j}
      \E_h\left[e^{C(h)}e^{a(h)}\right]
     \text { and }
     \Psi_j^\pm(\sigma,-1)
    =e^{-\lambda_j\delta_j}
      \E_h\left[e^{C(h)}e^{-a(h)}\right].
\]
Hence if we uniformly choose the sign, the expectation of potential function will be
\begin{align}
    \frac12\bigl(
      \Psi_j^\pm(\sigma,+1)+\Psi_j^\pm(\sigma,-1)
    \bigr)
    &=e^{-\lambda_j\delta_j}
      \E_h\left[e^{C(h)}\cosh(a(h))\right] \notag\\
    &\le e^{-\lambda_j\delta_j}
      \E_h\left[e^{C(h)}e^{a(h)^2/2}\right] \notag\\
    &=\Psi_j^\pm(\sigma),
    \label{eq:conditional-average}
\end{align}
where we used $\cosh x\le e^{x^2/2}$. Summing \eqref{eq:conditional-average} over all objects and both choices of sign in the exponent gives
$\frac12\bigl(\Phi(\sigma,+1)+\Phi(\sigma,-1)\bigr) \le\Phi(\sigma).$
Therefore,
$\min\{\Phi(\sigma,+1),\Phi(\sigma,-1)\} \le\Phi(\sigma).$
Choose a minimizing sign and continue. After all $md$ signs have been fixed, the resulting complete assignment still satisfies $\Phi(\sigma)<\frac12.$ By claim~\ref{claim:potential func} and claim~\ref{claim:initial potential}, we have a complete sign whose potential is less than that of initial \(\Phi(\varnothing)\) and for each vector \(v_j\), \(\Psi^+_j(\sigma)+\Psi^-_j(\sigma)\le \Phi(\sigma)< 1 \), thus \(
    \big|\norm{Av_j}^2-1\big|<\delta_j,
     \forall j\in[L].
\)
% If some event $j$ violated the desired estimate, then
% \[
%     \big|\norm{Av_j}^2-1\big|
%     =\big|\sigma^\top B_{v_j}\sigma\big|
%     \ge\delta_j.
% \]
% In that case either $\Psi_j^+(\sigma)\ge1$ or $\Psi_j^-(\sigma)\ge1$, contradicting $\Phi(\sigma)<1/2$. We conclude that
% \[
%     \big|\norm{Av_j}^2-1\big|<\delta_j
%     \qquad (j\in[L]),
% \]
% as required.
\end{proof}

Now we state how to efficiently decide the sign pattern. The basic idea is following the proof of Lemma~\ref{lem:existence}. We compute the total potential and each time choose the sign minimizing the total potential. Repeat this procedure entry by entry until obtain a complete assignment.

\begin{lemma}[Efficient construction]\label{lem:evaluation}
Under the setting of Lemma~\ref{lem:signing}, there is a deterministic algorithm with input \(\{(v_j,\delta_j)\}_{j=1}^L\) and output the desired projection matrix \(A\) in \(O (mdL)\) real operations.
\end{lemma}
\begin{proof}
Recall that for $(v_j,\delta_j)_{j=1}^L$, $\forall j\in [L]$ we set
$\lambda_j=\frac{m\delta_j}{2(1+\delta_j)}$ and the two potentials
$\Psi_j^\pm(\sigma)  =e^{-\lambda_j\delta_j} \E\exp\bigl(\pm\lambda_j g(\sigma)^\top B_{v_j}g(\sigma)\bigr).$
The algorithm chooses each sign according to the \emph{total} potential
\(\Phi(\sigma)
    =\sum_{j=1}^L
      \bigl(\Psi_j^+(\sigma)+\Psi_j^-(\sigma)\bigr).
\)
The general idea is that we choose sign \(s\in\{\pm 1\}\) such that \(\Phi(\sigma,s)\) is the smaller one in \(\Phi(\sigma,\pm 1)\) each time.
Thus we reduce the sign decision procedure to eveluation of potential function.
% \begin{equation}\label{eq:framework-total-potential}
%     \Phi(\sigma)
%     =\sum_{j=1}^L
%       \bigl(\Psi_j^+(\sigma)+\Psi_j^-(\sigma)\bigr).
% \end{equation}
% \paragraph{Evaluation for a single potential function \(\Psi\).}
%For the derivation, fix one object \knote{Modify all these using of ``event''. It is totally not standard. } $(v,\delta)$ and one of its two potentials.  
\paragraph{Evaluation of potential function}
We will use its index \(j\) to denote the corresponding pair \((v_j,\delta_j)\). Afterwards, we will compute the potential function \(\Psi_j^\pm(\sigma).\)
Write $\lambda_j=\frac{m\delta_j}{2(1+\delta_j)}$ and
$\alpha_j^\pm=\pm \frac {\lambda_j} m$.  \(0\le \delta_j\le 1\) gives $|\alpha_j|\le \frac 14$. We will also use \(\alpha_j\) to denote this figure when the sign is clear from context. 
For any vector \(v_j\in S^{d-1}\), we use \(B'_{v_j}\) to denote the matrix \(v_jv_j^\top-\operatorname{diag}( v_j[1]^2,\dots, v_j[d]^2 )\) where \(v_j[\ell]\) is the \(\ell\)-th coordinate of vector \(v_j\).
Decompose $g(\sigma)$ canonically into its $m$ rows where each row is a $d$-dimension vector.  
A position in the sign matrix is indexed by a pair
\(
  (\ell,k)\in[m]\times[d],
\)
where \(\ell\) specifies the row and \(k\) specifies the coordinate
within that row. We use \(\sigma_{\ell ,k}\) to denote this element. Fix the lexicographic ordering
\(
    (1,1),(1,2),\ldots,(1,d),
    (2,1),\ldots,(m,d)
\)
of these \(md\) positions.  We will decide the sign pattern follow this order entry by entry.

For every row \(\ell\in[m]\), let
\(
     P_\ell
       =
       \{k\in[d]:(\ell,k)\text{ has already been assigned}\},
     U_\ell
       =
       [d]\setminus  P_\ell.
\)
Define the random vector
\(g^{(\ell)}(\sigma)\in\mathbb{R}^d\) coordinatewise by
\[
    g_k^{(\ell)}(\sigma)
    =
    \begin{cases}
        \sigma_{\ell, k},
            & k\in P_\ell,\\
        G_{\ell, k},
            & k\in  U_\ell,
    \end{cases}
\]
where all variables \(G_{\ell, k}\) follows standard Gaussian distribution \(\mathcal N(0,1)\) independently.  Write the \(m\) row
vectors as
\[
    g(\sigma)
      =
      \begin{pmatrix}
          g^{(1)}(\sigma)\\
          \vdots\\
          g^{(m)}(\sigma)
      \end{pmatrix}
      \in\mathbb{R}^{md}.
\]

For a partial assignment, recall that the potential is
\(
    \Psi_j^\pm(\sigma)
      =
      e^{-\lambda_j\delta_j}
      \E\exp\left(
         m\alpha_j\,
         g(\sigma)^\top B_{v_j} g(\sigma)
      \right).
\)
By the block-diagonal structure of \(B_{v_j}=\frac 1m I_m\otimes B'_{v_j}\), we have
\begin{equation}\label{eq:framework-row-decomposition}
    g(\sigma)^\top B_{v_j} g(\sigma)
      =
     \frac 1m \sum_{\ell=1}^m
      g^{(\ell)}(\sigma)^\top
      B'_{v_j}g^{(\ell)}(\sigma).
\end{equation}
Thus the quadratic form is a sum of \(m\) row contributions.  Since
the unassigned Gaussian variables in distinct rows are independent,
the exponential factors as
\begin{equation}
    \Psi_j^\pm (\sigma)
      =
      e^{-\lambda_j\delta_j}
      \E
      \prod_{\ell=1}^m
      \exp\left(
          \alpha_j\,
         g^{(\ell)}(\sigma)^\top
         B'_{v_j}g^{(\ell)}(\sigma)
      \right) 
      =
      e^{-\lambda_j\delta_j}
      \prod_{\ell=1}^m R_{j,\ell}
    \label{eq:framework-potential-product}
\end{equation}
where the factor contributed by row \(\ell\) is
\begin{equation}\label{eq:framework-row-factor-definition}
    R_{j,\ell} = \E
      \exp\left(
         \alpha_j\,
         g^{(\ell)}(\sigma)^\top
         B'_{v_j}g^{(\ell)}(\sigma)
      \right).
\end{equation}
It therefore suffices to evaluate one row factor.

For row \(\ell\), let
$P_\ell$ and $U_\ell$ be the assigned and unassigned coordinates respectively, the same as previous definition.
Define
\(
    p_{j,\ell}=\sum_{k\in P_\ell}\sigma_{\ell,k}v_j[k],
    a_{j,\ell}=\sum_{k\in P_\ell}v_j[k]^2.
\)
Let vector $\mathbf z^{j,\ell}=(z^{j,\ell}_k)_{k\in U_\ell}\sim\mathcal N(0,I_{|U_\ell|})$, the row factor is
\begin{equation}\label{eq:framework-row-integral}
    R_{j,\ell}=\E_z\exp\left(
      \alpha_j \left[(p_{j,\ell}+(v_j)_{U_\ell}^\top \mathbf z^{j,\ell})^2-a_{j,\ell}
        -\sum_{k\in U_\ell}v_j[k]^2(z^{j,\ell}_k)^2\right]
    \right).
\end{equation}
where \((v_j)_{U_\ell}\) denotes the restriction of \(v_j\) to the
coordinates indexed by \(U_\ell\).
Expanding the square, plugging the Gaussian density, putting
\[
    D_{j,\ell}=\diag(1+2\alpha_j v_j[k]^2)_{k\in U_\ell},
    \qquad
    K_{j,\ell}=D_{j,\ell}-2\alpha_j (v_j)_{U_\ell} (v_j)_{U_\ell}^\top,
    \qquad
    b_{j,\ell}=2\alpha_j p_{j,\ell} (v_j)_{U_\ell},
\]
we can get
\begin{align}
    R_{j,\ell}
    &=e^{\alpha_j p_{j,\ell}^2-\alpha_j a_{j,\ell}}(2\pi)^{-|U_\ell|/2}
      \int_{\R^{|U_\ell|}}
        \exp\left(-\frac12 (\mathbf z ^{j,\ell})^\top K_{j,\ell} \mathbf z ^ {j,\ell} +b_{j,\ell} ^\top \mathbf z^{j,\ell}\right)\,d \mathbf z
        \notag\\
    &=e^{\alpha_j p_{j,\ell}^2-\alpha_j a_{j,\ell}}
      \det(K_{j,\ell})^{-1/2}
      \exp\left(\frac12b_{j,\ell}^\top K_{j,\ell}^{-1}b_{j,\ell}\right).
      \label{eq:framework-gaussian-integral}
\end{align}
Here the last step is by Lemma~\ref{fact:gaussian-int}.
The matrix $K_{j,\ell}$ is positive definite. Indeed, it is a principal
submatrix of $I_d-2\alpha_j(v_jv_j^\top-\diag(v_j[1]^2,\ldots,v_j[d]^2))$,
whose eigenvalues are at least $1-2|\alpha_j|>0$.

Define the scalar quantities
\begin{equation}\label{eq:framework-DTJ}
    M_{j,\ell}=\prod_{k\in U_\ell}(1+2\alpha_j v_j[k]^2),
    \qquad
    T_{j,\ell}=\sum_{k\in U_\ell}\frac{v_j[k]^2}{1+2\alpha_j v_j[k]^2},
    \qquad
    J_{j,\ell}=1-2\alpha_j T_{j,\ell}.
\end{equation}
The matrix determinant lemma~\ref{fact:matrix-determinant-lemma} and the Sherman--Morrison formula~\ref{fact:sherman-morrison} give,
respectively,
\begin{align*}
    \det(K_{j,\ell})
    =\det(D_{j,\ell})\bigl(1-2\alpha_j (v_j)_{U_\ell} ^\top D_{j,\ell} ^{-1} (v_j)_{U_\ell} \bigr)
      =M_{j,\ell}J_{j,\ell}, \quad
    K_{j,\ell}^{-1}
    =D_{j,\ell}^{-1}
      +\frac{2\alpha_j D_{j,\ell}^{-1} (v_j)_{U_\ell} (v_j)_{U_\ell}^\top D_{j,\ell}^{-1}}{J_{j,\ell}}.
\end{align*}
Since $(v_j)_{U_\ell} ^\top D_{j,\ell}^{-1} (v_j)_{U_\ell}=T_{j,\ell}$, the second identity yields
\begin{align*}
    (v_j)_{U_\ell} ^\top K_{j,\ell}^{-1} (v_j)_{U_\ell}
    =T_{j,\ell}+\frac{2\alpha_j T_{j,\ell}^2}{J_{j,\ell}}
      =\frac{T_{j,\ell}}{J_{j,\ell}},\quad
    \frac12b_{j,\ell}^\top K_{j,\ell}^{-1}b_{j,\ell}
    =2\alpha_j^2p_{j,\ell}^2\frac{T_{j,\ell}}{J_{j,\ell}}.
\end{align*}
Substituting these expressions into
\eqref{eq:framework-gaussian-integral} and using $J_{j,\ell}+2\alpha_j T_{j,\ell}=1$ gives
\begin{align}\label{eq:framework-row-factor}
    R_{j,\ell}
    &=(M_{j,\ell}J_{j,\ell})^{-1/2}
      \exp\left(
        \alpha_j p_{j,\ell}^2-\alpha_j a_{j,\ell}
        +\frac{2\alpha_j^2p_{j,\ell}^2T_{j,\ell}}{J_{j,\ell}}
      \right) \notag \\
    &=(M_{j,\ell}J_{j,\ell})^{-1/2}
      \exp\left(\frac{\alpha_j p_{j,\ell}^2}{J_{j,\ell}}-\alpha_j a_{j,\ell}\right).
\end{align}
% Thus the maintained row factor is
% \begin{equation}\label{eq:framework-row-factor}
%     R=(DJ)^{-1/2}
%       \exp\left(\frac{\alpha p^2}{J}-\alpha a\right).
% \end{equation}
When $U_\ell =\varnothing$, the conventions $M_{j,\ell}=J_{j,\ell}=1$ and $T_{j,\ell}=0$ make
\eqref{eq:framework-row-factor} valid as well.

Now we will consider potential \(\Psi_j^\pm(\sigma)\) by multiplying all row's contribution \(R_{j,\ell}, \ell \in [m]\) together. 
For each  $j\in [L]$, row $\ell\in[m] $, and choice of sign in potential \(\Psi_j^\pm\),
we will maintain the row state
\[
    p_{j,\ell},\quad a_{j,\ell},\quad
    M_{j,\ell}^\pm,\quad T_{j,\ell}^\pm,\quad
    J_{j,\ell}^\pm.
\]
The first two quantities do not depend on the sign. Let
$R_{j,\ell}^\pm(\sigma)$ be the corresponding value of
\eqref{eq:framework-row-factor}. The potential for one object \((v_j,\delta_j)\) is
\begin{equation}\label{eq:framework-product}
    \Psi_j^\pm(\sigma)
    =e^{-\lambda_j\delta_j}
      \prod_{\ell=1}^m R_{j,\ell}^\pm(\sigma).
\end{equation}

We decide the sign entry by entry with the lexicographic order.
Suppose the next unassigned entry is in row $\ell$, column $k$.
For a candidate sign $s\in\{+1,-1\}$, write $\sigma^{(s)}$ for the
assignment obtained by fixing $\sigma_{\ell, k}=s$.
If $v_j[k]\ne0$, the affected row state for index $j$ becomes
\begin{align}\label{eq:update}
    p_{j,\ell}^{(s)}
      &=p_{j,\ell}+s \cdot v_j[k],
    &a_{j,\ell}^{(s)}
      &=a_{j,\ell}+v_j[k]^2,\\ \notag
    M_{j,\ell}^{\pm,(s)}
      &=\frac{M_{j,\ell}^\pm}
              {1+2\alpha_j^\pm v_j[k]^2},
    &T_{j,\ell}^{\pm,(s)}
      &=T_{j,\ell}^\pm
        -\frac{v_j[k]^2}{1+2\alpha_j^\pm v_j[k]^2},\\ \notag
    J_{j,\ell}^{\pm,(s)}
      &=J_{j,\ell}^\pm
        +\frac{2\alpha_j^\pm v_j[k]^2}
               {1+2\alpha_j^\pm v_j[k]^2}.
\end{align}
Here superscript $(s)$ denotes the candidate state. Evaluating
\eqref{eq:framework-row-factor} at the candidate state gives
$R_{j,\ell}^\pm(\sigma^{(s)})$. All other rows are unchanged, so
\begin{equation}\label{eq:framework-ratio-update}
    \Psi_j^\pm(\sigma^{(s)})
    =\Psi_j^\pm(\sigma)
      \frac{R_{j,\ell}^\pm(\sigma^{(s)})}
           {R_{j,\ell}^\pm(\sigma)}.
\end{equation}
For objects \((v_j,\delta_j)\) with $v_j[k]=0$, neither potential changes. Consequently,
\begin{align}
    \Phi(\sigma^{(s)})
    &=\Phi(\sigma)
      +\sum_{j:\,v_j[k]\ne0}
       \Bigl[
         \Psi_j^+(\sigma^{(s)})-\Psi_j^+(\sigma)
         +\Psi_j^-(\sigma^{(s)})-\Psi_j^-(\sigma)
       \Bigr].
       \label{eq:framework-candidate-total}
\end{align}
Compute \eqref{eq:framework-candidate-total} for both values of $s$ and
choose the smaller one. Since
\(
    \frac{\Phi(\sigma^{(+1)})+\Phi(\sigma^{(-1)})}{2}
    \le\Phi(\sigma),
\)
the selected sign never increases the total potential.

\paragraph{Running time.}
For each coordinate \(k\in[d]\), we first construct the list
\(
    \mathcal I_k=\{j\in[L]:v_j[k]\neq0\}.
\)
The total size of these lists is
\(
    \sum_{k=1}^d|\mathcal I_k|
      =\sum_{j=1}^L
        \bigl|\{k\in[d]:v_j[k]\neq0\}\bigr|
\), denote this figure by \(\operatorname{NNZ}(V)\) where \(V=\{v_1,\dots,v_L\}.\)
The lists can be constructed in
\(O(dL)\) operations.

We next initialize the quantities maintained for every object and row.
For each \(j\in[L]\), \(\ell\in[m]\), and choice of potential sign, we
compute
\[
    p_{j,\ell},\quad a_{j,\ell},\quad
    M_{j,\ell}^{\pm},\quad T_{j,\ell}^{\pm},\quad
    J_{j,\ell}^{\pm},\quad R_{j,\ell}^{\pm},
\]
following equation \eqref{eq:framework-row-factor} and \eqref{eq:update}.
Then we compute the individual potentials
\(\Psi_j^\pm\) and their sum \(\Phi\) with \eqref{eq:framework-ratio-update} and \eqref{eq:framework-candidate-total}.

Computing \(M_{j,\ell}^{\pm}\) and \(T_{j,\ell}^{\pm}\) requires scanning
the nonzero coordinates of \(v_j\); all the remaining quantities then
require only a constant number of real-arithmetic operations.
Consequently, initialization over all \(m\) rows takes
\(
    O\bigl(m\NNZ(V)+mL\bigr),
\)

Now consider fixing the entry \(\sigma_{\ell , k}\). Only the objects
indexed by \(j\in\mathcal I_k\) can be affected. For each such object,
we evaluate the two candidate assignments \(s\in\{+1,-1\}\).
For either candidate, the update formulas in \eqref{eq:update}, the
row-factor formula \eqref{eq:framework-row-factor}, and the ratio
formula \eqref{eq:framework-ratio-update} require only a constant
number of operations for each of the two potentials. Moreover, because
the total potential \(\Phi\) is maintained explicitly, the two candidate
values of \(\Phi\) can be computed from
\eqref{eq:framework-candidate-total} by scanning only
\(\mathcal I_k\).
After choosing the better sign, we commit the corresponding states and
update \(\Phi\), again in \(O(|\mathcal I_k|)\) operations.

For a fixed row \(\ell\), the total update cost over all coordinates is
therefore
\(
    O\left(\sum_{k=1}^d|\mathcal I_k|\right)
      =O\bigl(\NNZ(V)\bigr).
\)
Summing over the \(m\) rows gives \(O(m\NNZ(V))\) operations.
Writing the \(md\) entries of the sign matrix costs an additional
\(O(md)\) operations. Thus the overall running time is
\(
    O\bigl(mdL+md+m\NNZ(V)\bigr)=O(mdL).
\)

\end{proof}

\begin{proof}[Proof of Lemma~\ref{lem:signing}]
The result follows immediately by combining
Lemma~\ref{lem:existence} and Lemma~\ref{lem:evaluation}.
\end{proof}
\section{Computing the extension vector by projected subgradient descent}
\label{sec:query-subgradient}

\begin{lemma}[\cite{NN19} lemma 3.1] \label{lem:correlation}
Let $x_1,\dots,x_n$ be nonzero points in $\R^d$ and let $v_i=x_i/\|x_i\|$. Suppose that projection $A:\R^d\to \R^m$ provides $\eta$-convex hull distortion for $V = \{v_1, -v_1, \dots , v_n, -v_n\}$. Then, for any $u \in \R^d$ , there exists a $u'\in \R^m$ such that $\|u'\|\le\|u\|$ and $|\langle u',Av_i\rangle-\langle u,v_i\rangle|\le \eta \|u\|, \forall i.$
\end{lemma}

The lemma above guarantees
the existence of $u'$ in the target space for an arbitrary query vector $u$ in the data space such that $\|u'\|\le\|u\|$ and $|\langle u',Av_i\rangle-\langle u,v_i\rangle|\le \eta, \forall i$. 
We next give a
deterministic procedure to find one.

Fix a query $q\notin X$, and choose a closest terminal $x_k$ to $q$, breaking
ties by the smallest index.  Put $\rho=\norm{q-x_k}>0$.  For each
$i\ne k$, define the following normalized vector and scalar:
\begin{equation}\label{eq:query-subgradient-data}
\begin{aligned}
    a_i
      &=A\left(\frac{x_i-x_k}{\norm{x_i-x_k}}\right)
        =\frac{Ax_i-Ax_k}{\norm{x_i-x_k}},\\
    c_i
      &=\left\langle
          \frac{q-x_k}{\rho},
          \frac{x_i-x_k}{\norm{x_i-x_k}}
        \right\rangle
        =\frac{\ip{q-x_k}{x_i-x_k}}
               {\norm{q-x_k}\norm{x_i-x_k}}.
\end{aligned}
\end{equation} 
Consider the convex optimization problem
\begin{equation}\label{eq:query-subgradient-objective}
    \min_{w\in B_2^m} f(w),\qquad
    f(w)=\max_{i\ne k}\bigl|\ip{w}{a_i}-c_i\bigr|.
\end{equation}
We indicate here that the optimum value is small enough.
Let
$v_i=(x_i-x_k)/\norm{x_i-x_k}$, $Y_k=\{\pm v_i:i\neq k \}$ and let $u$ be $(q-x_k)/\rho$ .  Then $\norm u\le1$, $a_i=Av_i$, and $c_i=\ip u{v_i}$.
Suppose the projection \(A\) has \(\eta\)-convex hull distortion for \(Y_k\).
Implement Lemma~\ref{lem:correlation} on $Y_k$ directly gives
\begin{equation}\label{eq:query-subgradient-optimum}
    \min_{w\in B_2^m}f(w)\le\eta.
\end{equation} 

\begin{lemma}[Deterministic approximate solution]
\label{lem:query-subgradient}
Let $0<\eta\le1/2$, set $h=\eta/4$ and
$T=\lceil4/\eta^2\rceil$. 
% Starting at $w_0=0$, projected subgradient
% descent on \eqref{eq:query-subgradient-objective} 
There is a deterministic algorithm that
returns a vector
$w\in B_2^m$ with $f(w)\le2\eta$ within $T$ iterations.  Given the
vectors $a_i$ and scalars $c_i$ in \eqref{eq:query-subgradient-data}, the computation uses
$O(nm\eta^{-2})$ arithmetic operations.
\end{lemma}

\begin{proof}
We first describe an elementary property of the objective function defined in \eqref{eq:query-subgradient-objective}.
\begin{claim}\label{claim:Lipschitz}
    \(f\) is 2-Lipschitz.
\end{claim}
\begin{proof}
The linear projection \(A\) has \(\eta\)-convex hull distortion on \(\{\pm \frac{x_i-x_k}{\norm{x_i-x_k}}:i\ne k\}\). 
If considering \(a_i=A\frac{x_i-x_k}{\norm{x_i-x_k}}\), then \(\|a_i\|^2\le 1+\eta <2\) and hence \(\|a_i\|<2\). For different vectors \(w_1,w_2\), suppose \(f(w_2)=\bigl|\ip{w_2}{a_{i_2}}-c_{i_2}\bigr|>f(w_1)=\bigl|\ip{w_1}{a_{i_1}}-c_{i_1}\bigr|\), then
\begin{align*}
    f(w_2)-f(w_1)\le \bigl|\ip{w_2}{a_{i_2}}-c_{i_2}\bigr|-\bigl|\ip{w_1}{a_{i_2}}-c_{i_2}\bigr|
    \le \big| \ip{w_2-w_1}{a_{i_2}} \big| \le 2\|w_2-w_1\|.
\end{align*}
\end{proof} 
We now state the property about gradient descent. Start from \(w_0=\mathbf 0\).
At iteration $t$, choose the smallest index $i_t\ne k$ attaining the
maximum in \eqref{eq:query-subgradient-objective}, namely \(i_t\) satisfies \(f(w_t)=|\langle w_t,a_{i_t}\rangle -c_{i_t}|\), and write
$r_t=\ip{w_t}{a_{i_t}}-c_{i_t}$.  If $r_t\ne0$, set
\(
    g_t=\operatorname{sign}(r_t)a_{i_t};
\)
if $r_t=0$, then $f(w_t)=0$, and we set $g_t=0$. 
We claim the following.
\begin{claim}\label{claim:subgradient-of-f}
    \(g_t\) is a subgradient at \(w_t\), namely for every
$v\in\R^m$, 
\(
    f(v) \ge  f(w_t)+\ip{g_t}{v-w_t}.
\)
\end{claim}
\begin{proof}
If \(r_t=0\), then \(g_t=0\) and \(f(w_t)=0\).
Then the inequality holds since \(f\) is nonnegative. If \(r_t\neq 0\), then
for every \(v\in\mathbb{R}^m\), the following inequality holds:
\begin{align*}
    f(v)  =\max_{i\ne k}\bigl|\ip{v}{a_i}-c_i\bigr|
    &\geq
    \operatorname{sgn}(r_t)
    \bigl(\langle v,a_{i_t}\rangle-c_{i_t}\bigr)\\
    &=
    \operatorname{sgn}(r_t)
    \bigl(\langle w_t,a_{i_t}\rangle-c_{i_t}\bigr)
    +
    \left\langle
        \operatorname{sgn}(r_t)a_{i_t},
        v-w_t
    \right\rangle\\
    &=
    f(w_t)+\langle g_t,v-w_t\rangle,
\end{align*}
where the last equality is due to our definition of $i_t$.
\end{proof}
We will update \(w\) in each iteration by taking the projected subgradient step
\begin{equation}\label{eq:query-subgradient-step}
    w_{t+1}
      =\operatorname{proj}_{B_2^m}(w_t-hg_t),
    \qquad
    \text{where }\operatorname{proj}_{B_2^m}(v)
      :=\frac{v}{\max\{1,\norm v\}}.
\end{equation}
Let $w_*\in B_2^m$ minimize $f$.
Notice that $\|w_*\|\le 1$ gives $\operatorname{proj}_{B_2^m}(w_*)=w_*$.
%Since Euclidean projection is nonexpansive by lemma~\ref{lem:proj_non_expansive},
%and $\|w_*\|\le 1$ gives $\operatorname{proj}_{B_2^m}(w_*)=w_*$, we obtain
By Lemma~\ref{lem:proj_non_expansive} we have
\begin{align*}
    \norm{w_{t+1}-w_*}^2
    &=\|\operatorname{proj}(w_t-hg_t)-\operatorname{proj}(w_*)\|^2\\
    &\le\norm{w_t-hg_t-w_*}^2\\
    &=\norm{w_t-w_*}^2
      -2h\ip{g_t}{w_t-w_*}+h^2\norm{g_t}^2\\
    &\le\norm{w_t-w_*}^2
      -2h\bigl(f(w_t)-f(w_*)\bigr)+h^2\norm{g_t}^2,
\end{align*}
where the last inequality is due to Claim~\ref{claim:subgradient-of-f}.
So \[\norm{w_{t+1}-w_*}^2 -  \norm{w_t-w_*}^2 \le -2h\bigl(f(w_t)-f(w_*)\bigr)+h^2\norm{g_t}^2.\]
Summing over $t=0,\ldots,T-1$ telescopes the squared-distance terms.
As $w_0=0$, $\norm{w_*}\le1$, and $\norm{g_t}=\norm{a_{i_t}}\le2$, it follows
that
\[
    2h\sum_{t=0}^{T-1}\bigl(f(w_t)-f(w_*)\bigr)
      \le \norm{w_0-w_*}^2-\norm{w_T-w_*}^2
           +h^2\sum_{t=0}^{T-1}\norm{g_t}^2
      \le 1+4h^2T.
\]
Hence
\begin{equation}\label{eq:query-subgradient-rate}
    \min_{0\le t<T}f(w_t)-f(w_*)
      \le \frac{1}{2hT}+2h
      \le\eta.
\end{equation}
Return the $w_t$ whose $t$ minimizes $f(w_t)$, breaking ties by choosing
the smallest index.  
Equation
\eqref{eq:query-subgradient-optimum} and \eqref{eq:query-subgradient-rate} gives $f(w_t)\le2\eta$.

Now we consider time complexity.
Each iteration of the gradient descent evaluates $n-1$ inner products in $\R^m$ to compute $f(w)$, identifies
$i_t$, and projects one vector onto $B_2^m$.
This cost $O(nm)$ steps in total.
Since there are $T=O(\eta^{-2})$ iterations, the claimed operation count follows.
\end{proof}

\section{Putting everything together}
\label{sec:putting-everything-together}

We now combine the previous sections to give the eventual proof of the main theorem~\ref{thm:main-result-real} and Corollary~\ref{cor:main-result-real}. 

Let
\(X=\{x_1,\ldots,x_n\}\subseteq\mathbb R^d\) be a set of distinct
terminals, where \(n\ge 2\). 
Let \(0<\varepsilon\le 1/2\). Set
\(\eta=\varepsilon/6\).  
\paragraph{Final construction}
Let
\(
    E=\operatorname{span}\{x_i-x_1:i\in[n]\}\subseteq\mathbb R^d
    \text{ and } r=\dim(E)\le n-1,
\)
let \(U\in\mathbb R^{d\times r}\) be a matrix whose columns form an orthonormal basis of \(E\).
Define
\(
    z_i=U^\top(x_i-x_1)\in\mathbb R^r.
\)
For each \(k\in[n]\), define the normalized terminal directions
\[
    Y_k=
    \left\{
       \pm\frac{z_i-z_k}{\|z_i-z_k\|}:i\ne k
    \right\}\subseteq S^{r-1}.
\]
Fix an integer \(S\) which satisfies \(2\le S\le\eta^{-2}\), and set
\begin{equation}\label{eq:assembly-parameters-polished}
    \delta_s=\frac18\min\{\eta\sqrt{s},\eta^2S\}
    \quad(s= 1,2, \ldots, S),
    \qquad
    m=\left\lceil
       \frac{512\eta^{-4}}{S}
       \log\bigl(32n(n-1)\bigr)
    \right\rceil.
\end{equation}
For each \(k\in[n]\) and each  \(1\le s\le S\), enumerate the empirical
averages
\begin{align}\label{eq:test-emperical}
    E_s(Y_k)=
    \left\{
        \frac1s\sum_{\ell=1}^s y_\ell:
        (y_1,\dots,y_s)\in Y_k\times \dots \times Y_k
    \right\}.
\end{align}
We construct a list  \( \mathcal{L} = \{(\widetilde z,\delta_s): \widetilde z=z/\|z\|, z\in E_s(Y_k)\setminus\{\mathbf 0\},1\le s\le S, k\in [n]\}\). 
Next we call Lemma~\ref{lem:signing} using $\mathcal{L}$ to
produces a single map \(A':\mathbb R^r\to\mathbb R^m\).
For each terminal, define
\begin{align}\label{eq:embedding of terminal}
     F(x_i)=\bigl(A'z_i,0\bigr)\in\mathbb R^{m+1}.
\end{align}
For a query \(q\notin X\), choose a closest terminal \(x_k\), breaking
ties by the smallest index, and set
\(
    \rho=\|q-x_k\|>0,
    \widehat q=U^\top(q-x_1)\in\mathbb R^r.
\)
Let \(a_i=\frac{A'(z_i-z_k)}{\|z_i-z_k\|}\) and \(c_i=\left\langle
          \frac{\widehat q-z_k}{\rho},
          \frac{z_i-z_k}{\|z_i-z_k\|}
       \right\rangle\),
call Lemma~\ref{lem:query-subgradient} directly with input \(\{a_i,c_i:i\ne k  \text{ and }  1\le i\le n\}\), we can get a vector \(w\).
Define the terminal embedding of query points \(q\) as:
\begin{equation}\label{eq:assembly-extension-polished}
    F(q)=
    \left(
       A'z_k+\rho w,\,
       \rho\sqrt{1-\|w\|^2}
    \right).
\end{equation}

This is our construction of terminal embedding. We then establish that the construction is well-defined and analyze its properties.

\paragraph{The space spanned by the subtractions of terminals}
Columns of \(U\) form an orthonormal basis of span space \(E\),
thus \(U^\top U=I_r\).
Since every subtraction of terminals belongs to \(E\), for all \(i,j,k,\ell\in[n]\), we have
\begin{align}\label{eq:terminal direction}
    \|z_i-z_j\|=\|x_i-x_j\|,
    \qquad
    \langle z_i-z_j,z_k-z_\ell\rangle
    =\langle x_i-x_j,x_k-x_\ell\rangle.
\end{align}
    
\paragraph{The map with good convex hull distortion} 
We call Lemma~\ref{lem:signing} with input list $\mathcal{L}$ to obtain the map \(A':\mathbb R^r\to\mathbb R^m\). 
% For every nonzero \(z\in E_s(Y_k)\), form
% \(\widetilde z=z/\|z\|\)
% and its corresponding distortion tolerance \(\delta_s\).
% and include the signing test
% \begin{equation}\label{eq:assembly-test-polished}
%     \left|\|A'\widetilde z\|^2-1\right|\le \delta_s.
% \end{equation}
% We put all of the  empirical averages vector and its corresponding distortion tolerance
%  into the list \(\{(\widetilde z,\delta_s): z\in \E_s(Y_k),1\le s\le S, k\in [n]\}\). Since \(|Y_k|\le 2(n-1)\), 
The size of the list \(\mathcal{L}\) is at most
\begin{equation}\label{eq:assembly-H-polished}
    L\le n\sum_{1\le s\le S}(2n-2)^s.
\end{equation}
  
Here we need to show the inequality \eqref{eq:initial-budget} of  Lemma~\ref{lem:signing} holds.
Indeed,
for every \(s\le S\), the parameter choice gives
\begin{align*}
    \frac{m\delta_s^2}{8}
    \ge
       \log\bigl(32n(n-1)\bigr)
       \min\left\{\frac{s}{\eta^2S},S\right\}
    \ge s\log\bigl(32n(n-1)\bigr),
\end{align*}
where the last inequality uses \(S\le\eta^{-2}\) and \(s\le S\). 
Thus
the initial total potential is bounded by
\begin{align*}
    2n\sum_{\substack{1\le s\le S}}
       [2(n-1)]^s e^{-m\delta_s^2/8}
    % &\le
    %    2n\sum_{\substack{1\le s\le S}}(16n)^{-s}\\
    \le 2n\sum_{s=1}^{\infty}(16n)^{-s}
     =\frac{2n}{16n-1}<\frac14.
\end{align*}
This shows that inequality \eqref{eq:initial-budget} of  Lemma~\ref{lem:signing} is satisfied.

Now we show that $A'$ has a good convex hull distortion.  
By Lemma~\ref{lem:signing}, for any \(k\in [n]\) and any \(z\in E_s(Y_k)\),
we have \(\big|\|A'z\|^2-\|z\|^2\big|\le \delta_s\|z\|^2\). By Lemma~\ref{lem:certificate}, \(A'\) has additive convex-hull distortion less than \(\eta\) on \(Y_k\) for all \(k\in[n]\). In particular, for the vertices of the convex hull \(Y_k\), we have
\begin{equation}\label{eq:assembly-atom-polished}
    \left|\|A'(z_i-z_k)\|^2-\|z_i-z_k\|^2\right|
       \le \delta_1\|z_i-z_k\|^2,
    \qquad \delta_1\le\frac\eta8.
\end{equation}
% Rescaling each normalized
% test vector gives the corresponding relative-error estimate for every
% nonzero empirical average. Hence the empirical-average certificate
% implies that \(A'\) has additive convex-hull distortion less than \(\eta\)
% on every \(Y_k\). In particular, those average with \(s=1\) namely the vector itself imply
% \begin{equation}\label{eq:assembly-atom-polished}
%     \left|\|A'(z_i-z_k)\|^2-\|z_i-z_k\|^2\right|
%        \le \delta_1\|z_i-z_k\|^2,
%     \qquad \delta_1\le\frac\eta8.
% \end{equation}

\paragraph{The final embedding}\label{para:analysis}

We first verify that \eqref{eq:assembly-extension-polished} is well-defined.
Since \(A'\) has additive convex-hull distortion less than \(\eta\) on \(Y_k\), by Lemma~\ref{lem:correlation}, there exists \(w'\in \R^m\) such that \(\|w'\|\le 1\) and \(|\langle w',a_i\rangle -c_i|\le \eta \|\frac{\widehat q-z_k}{\rho}\| .\)
The vector \(\widehat q-z_k=U^\top(q-x_k)\) is the coordinate
representation of the orthogonal projection of \(q-x_k\) onto the
terminal span \(E\).
% Notice that the vector \(\widehat q-z_k\) is the component of \(q-x_k\) in the span $E$. 
Thus \(\frac{\widehat q-z_k}{\rho}=\frac{U^\top(q-x_k)}{\|q-x_k\|}\) is in the unit ball.  
Therefore, the optimum value of the minimax problem in
Lemma~\ref{lem:query-subgradient} is at most \(\eta\).
Applying that lemma to the pairs
\[
    a_i=\frac{A'(z_i-z_k)}{\norm{z_i-z_k}},
    \qquad
    c_i=
    \left\langle
       \frac{\widehat q-z_k}{\rho},
       \frac{z_i-z_k}{\norm{z_i-z_k}}
    \right\rangle,
    \qquad i\neq k,
\]
returns a vector \(w\in B_2^m\) satisfying 
% By Lemma~\ref{lem:query-subgradient}, the vector \(w\) returned in the subgradient procedure satisfies 
two properties:
First, \(w\) is in the unit ball. This shows that \eqref{eq:assembly-extension-polished} is well-defined.
Second,\begin{equation}\label{eq:assembly-correlation-polished}
        \left|
       \left\langle
          w,\frac{A'(z_i-z_k)}{\|z_i-z_k\|}
       \right\rangle
       -\left\langle
          \frac{\widehat q-z_k}{\rho},
          \frac{z_i-z_k}{\|z_i-z_k\|}
       \right\rangle
    \right|\le2\eta.
    \end{equation}
This shows \(\|F(q)-F(x_i)\|\) is close to \(\|q-x_i\|\) as following: 
% Correlation lifting on \(Y_k\), followed by the projected
% subgradient algorithm in Lemma~\ref{lem:query-subgradient}, produces \(w\in\mathbb R^m\) with \(\|w\|\le1\)
% such that, for every \(i\ne k\),
% \begin{equation}\label{eq:assembly-correlation-polished}
%     \left|
%        \left\langle
%           w,\frac{A'(z_i-z_k)}{\|z_i-z_k\|}
%        \right\rangle
%        -\left\langle
%           \frac{\widehat q-z_k}{\rho},
%           \frac{z_i-z_k}{\|z_i-z_k\|}
%        \right\rangle
%     \right|\le2\eta.
% \end{equation}
% Define
% \begin{equation}\label{eq:assembly-extension-polished}
%     F(q)=
%     \left(
%        A'z_k+\rho w,\,
%        \rho\sqrt{1-\|w\|^2}
%     \right).
% \end{equation}
% The final coordinate is well-defined because \(\|w\|\le1\), and it gives
% \(
%     \|F(q)-F(x_k)\|=\rho=\|q-x_k\|.
% \)
For terminal \(x_k\), \(\|F(q)-F(x_k)\|^2=\rho^2=\|q-x_k\|^2.\)
For any other terminal \(x_i\), we have
\begin{align*}
    \|F(q)-F(x_i)\|^2
    &=\rho^2+\|A'(z_i-z_k)\|^2
       -2\rho\left\langle w,A'(z_i-z_k)\right\rangle,\\
    \|q-x_i\|^2
    &=\rho^2+\|x_i-x_k\|^2
       -2\left\langle q-x_k,x_i-x_k\right\rangle.
\end{align*}
Using \eqref{eq:assembly-atom-polished} and
\eqref{eq:assembly-correlation-polished}, we obtain
\begin{align}
    \left|\|F(q)-F(x_i)\|^2-\|q-x_i\|^2\right|
    &\le
       \delta_1\|x_i-x_k\|^2
       +4\eta\|q-x_k\|\|x_i-x_k\| \notag \\
    &\le (4\delta_1+8\eta)\|q-x_i\|^2 \notag \\
    &\le\frac{17}{2}\eta\|q-x_i\|^2.
    \label{eq:error-on-embedding}
\end{align}
Here \(x_k\) is closest to \(q\), so
\(\|q-x_k\|\le\|q-x_i\|\). Then a triangle inequality gives
\(\|x_i-x_k\|\le2\|q-x_i\|\). Since \(\eta=\varepsilon/6\) and
\(17\varepsilon/12\le2\varepsilon-\varepsilon^2\) for
\(0<\varepsilon\le1/2\), by \eqref{eq:error-on-embedding} we have
\begin{align}\label{eq:terminal_embedding}
    (1-\varepsilon)\|q-x_i\|
    \le \|F(q)-F(x_i)\|
    \le (1+\varepsilon)\|q-x_i\|.
\end{align}
This handles the case $q \notin X$.
When \(q\in X\), suppose \(q=x_k\), for any \(i\ne k\),
\(\|F(q)-F(x_i)\|=\|A'(z_i-z_k)\|\). \eqref{eq:assembly-atom-polished}
gives \((1-\frac \eta 8) \|x_i-x_k\|^2 \le \|F(q)-F(x_i)\|^2\le  (1+\frac \eta 8) \|x_i-x_k\|^2\). Thus \eqref{eq:terminal_embedding} follows directly after taking square roots.
% the same conclusion follows directly from
% \eqref{eq:assembly-atom-polished} and the definition of $F(x_i)$.

\paragraph{Running time.}
We first analyze the preprocessing phase.  Let \(r=\dim(E)\).  Computing
an orthonormal basis of \(E\) and the coordinates
\(z_1,\ldots,z_n\in\mathbb R^r\) takes \(O(dnr)\) arithmetic operations,
for example by applying Gram--Schmidt orthogonalization.  Computing all pairwise terminal distances from these coordinates takes \(O(rn^2)\) additional
operations.  Since \(r\leq \min\{d,n-1\}\), these two costs are bounded by
\(
   O(dnr+rn^2)=O(dn^2).
\)
\(\mathcal L\) is a list made up of \(L\) normalized 
vectors, together with their tolerances.  Constructing 
these vectors and getting the desired projection \(A'\) has runtime 
\(O(mrL)\).
Finally, after the sign matrix \(A'\) has been obtained, computing
and storing the terminal images
\(
    b_i=A'z_i\in\mathbb R^m\text{ where } i\in[n]
\)
takes \(O(nmr)\) operations.  These  costs are absorbed by
\(O(mrL)\).  Moreover, \(L\geq n\) gives
\(nmr=O(mrL)\).  Thus we conclude that the total preprocessing time is
\begin{equation}\label{eq:assembly-preprocessing-polished}
    O\bigl(dn^2+mrL\bigr).
\end{equation}

We next analyze a query \(q\).  Computing the \(n\) distances
\(\|q-x_i\|\) and selecting a closest terminal \(x_k\) takes \(O(nd)\)
operations.  Computing
\(
    \widehat q=U^\top(q-x_1)\in\mathbb R^r
\)
takes \(O(dr)\) operations, which is absorbed by \(O(nd)\) because
\(r\leq n-1\).  Since the terminal images \(b_i=A'z_i\) and the terminal
distances have already been stored, all vectors
\(
    a_i=\frac{A'(z_i-z_k)}{\|z_i-z_k\|}
       =\frac{b_i-b_k}{\|z_i-z_k\|},
    i\neq k,
\)
can be constructed in \(O(nm)\) operations.  After the query-to-terminal
distances have been computed, each scalar \(c_i\) can be obtained in
constant time from
\(
    2\langle q-x_k,x_i-x_k\rangle
      =\|q-x_k\|^2+\|x_i-x_k\|^2-\|q-x_i\|^2,
\)
so constructing all the scalars \(c_i\) costs only \(O(n)\) additional
operations.
At each iteration, the projected subgradient algorithm evaluates the
\(n-1\) values
\(
    \bigl|\langle w,a_i\rangle-c_i\bigr|,
     i\neq k,
\)
and finds a maximizing index.  This requires \(O(nm)\) operations.  The
subgradient update and the projection onto \(B_2^m\) require \(O(m)\)
operations and are therefore absorbed by the same bound.  Since the number
of iterations is
\(
    T=\left\lceil\frac{4}{\eta^2}\right\rceil
      =O(\eta^{-2}),
\)
the optimization phase takes \(O(nm\eta^{-2})\) operations.  
Therefore the total query time is
\begin{equation}\label{eq:assembly-query-time-polished}
    O\bigl(nd+nm\eta^{-2}\bigr)
      =O\left(
          nd+\frac{n\eta^{-6}}{S}\log n
        \right).
\end{equation} 

The main theorem~\ref{thm:main-result-real} follows from the construction and analysis above.
% Computing an orthonormal basis of \(E\), the terminal coordinates, and
% the terminal distances takes \(O(dn^2)\) arithmetic operations. The
%  list \(\mathcal{L}\) has \(L\) vectors in \(\mathbb R^r\) with its corresponding tolerance, so its construction and
% the deterministic signing procedure take \(O(mrL)\) operations. Hence the
% preprocessing time is
% \begin{equation}\label{eq:assembly-preprocessing-polished}
%     O\bigl(dn^2+mrL\bigr).
% \end{equation}

% For a query point \(q\), computing all distances to the terminals and
% choosing the terminal with smallest distance takes \(O(nd)\) operations.  % The inner products
% % needed for \eqref{eq:assembly-correlation-polished} can be obtained from
% % \[
% %     2\langle q-x_k,x_i-x_k\rangle
% %        =\|q-x_k\|^2+\|x_i-x_k\|^2-\|q-x_i\|^2.
% % \]
% Constructing all \(a_i=A'(z_i-z_k)/\|z_i-z_k\|\) costs \(O(nm)\)
% operations. Each subgradient descent iteration scans the \(n-1\)
% terminal directions and costs \(O(nm)\) operations, while the number of
% iterations is \(T=\lceil4/\eta^2\rceil=O(\eta^{-2})\). Therefore,
% \begin{equation}\label{eq:assembly-query-time-polished}
%     O\bigl(nd+nm\eta^{-2}\bigr)
%     =O\left(nd+\frac{n\eta^{-6}}{S}\log n\right)
% \end{equation}
% arithmetic operations suffice for a query.
% This finishes the proof of the main theorem~\ref{thm:main-result-real}.

\paragraph{The role of \(S\).}
The parameter \(S\) controls the tradeoff between target dimension and
preprocessing. For every admissible \(S\),
\(
    m=O\left(\frac{\eta^{-4}}{S}\log n\right),
    L=n\sum_{\substack{1\le s\le S}}(2n-2)^s.
\)
For fixed \(S\), this gives \(L=O\big((2n)^{S+1}\big)\), and consequently
\(
    O\left(dn^2 + \frac{\eta^{-4}}{S}r\,(2n)^{S+1}\log n\right)
\)
operations suffice for preprocessing. Thus increasing \(S\) decreases
the target dimension but increases the number of elements in list \(\mathcal L\) and the
preprocessing cost.

\begin{table}[H]
\centering
\caption{The tradeoff determined by the parameter \(S\).}
\label{tab:S-tradeoff-polished}
\begin{tabular}{c|c|c|c|c}
\toprule
Choice of \(S\) & Target dimension \(m\) & Number of tests \(L\)
& Preprocessing time & Query time \\
\midrule
\(S=2\)
& \(O(\varepsilon^{-4}\log n)\)
& \(O(n^3)\)
& \(O(dn^2+\varepsilon^{-4}n^4\log n)\)
& \(O(nd+\varepsilon^{-6}n\log n)\) \\
\addlinespace
\(S=\Theta(\varepsilon^{-1})\)
& \(O(\varepsilon^{-3}\log n)\)
& \(n^{O(\varepsilon^{-1})}\)
& \(O(dn^2)+n^{O(\varepsilon^{-1})}\)
& \(O(nd+\varepsilon^{-5}n\log n)\) \\
\addlinespace
\(S=\Theta(\varepsilon^{-2})\)
& \(O(\varepsilon^{-2}\log n)\)
& \(n^{O(\varepsilon^{-2})}\)
& \(O(dn^2)+n^{O(\varepsilon^{-2})}\)
& \(O(nd+\varepsilon^{-4}n\log n)\) \\
\bottomrule
\end{tabular}
\end{table}

For the smallest target dimension, choose \(S\) to be the largest integer satisfying \(S\le\eta^{-2}\), hence
\(
    m=O(\eta^{-2}\log n)=O(\varepsilon^{-2}\log n)
    \text{ and }
    L=n^{O(\eta^{-2})}=n^{O(\varepsilon^{-2})}.
\)
The resulting preprocessing time is
$O\bigl(dn^2\bigr)+ n^{O(\varepsilon^{-2})} $,
and the query time is
$O\bigl(nd+\varepsilon^{-4}n\log n\bigr)$.
Corollary~\ref{cor:main-result-real} follows directly.

\section{Finite-Bit Implementation}
\label{sec:finite-bit-implementation}

The preceding construction is stated in the real-operation model,
which treats real arithmetic and comparisons as unit operation.  We now explain how to implement it with finite-precision binary version.  
% The discussion uses a standard rational-input model and allows the
% accuracy parameters in the algorithms to be decreased by constant
% factors.  These constant changes do not affect the asymptotic target
% dimension or the dependence of the running time on the number of tests.

We first formalize the finite-bit input.
For a rational number \(a=p/q\) in reduced
form, let the height of \(a\) denote the maximum of the binary
lengths of \(|p|\) and \(q\), \(\operatorname{ht}(a)\)  for short.
\textbf{The inputs are \(\{x_i\}_{i=1}^n\), error tolerance \(\varepsilon\) and query point \(q\).}
While each terminal \(x_i\in\mathbb{R}^d\) has rational
coordinates whose height is at most \(B\) bits and the accuracy parameter \(\varepsilon\) is rational and given in binary, with height \(B_\varepsilon\) .  For a query, assume \(q\in\mathbb{Q}^d\) has coordinate
with height at most \(B_q\). 

 Sums, subtractions, products, and quotients of the
rational numbers  have runtime polynomial in the number's height.
The final construction outputs rational approximations to the coordinates of the embedding in the real version.  Both terminals and query vectors are stated as rational of finite bit length.  This restriction is necessary because an arbitrary real query need not have a finite
binary description.

In the construction part, we will follow the framework of Section~\ref{sec:putting-everything-together}. Firstly we will use rational vectors to approximate the vertices of the convex hulls formed by different terminal directions, and then call Lemma~\ref{lem:signing} on these vectors with corresponding distortion tolerance to obtain the linear map. We will argue that if these vectors are approximated well enough, the linear map has small distortion on the real vectors as well. In the subgradient descent algorithm in Lemma~\ref{lem:query-subgradient}, we will similarly use rational vectors with high precision and the same for the final embedding construction. In a word, we will use rational vectors to approximate real vectors and compute with high precision during the whole procedure. 

We fix the notation \(\eta=\varepsilon/12\) from the main construction in the whole section.

\subsection{Rational approximations to the terminal directions}
In this part, we will give rational approximations to the terminal directions and analyze the distortion of convex hulls.
We want to approximate all directions formed by the terminals, namely  
\(
    y_{ik}=\frac{x_i-x_k}{\norm{x_i-x_k}}, i\ne k
\). We say a vector \(\widehat u\) \(\epsilon\)-approximate \(u\) if \(\norm{\widehat u-u}\le \epsilon.\)
\begin{claim}\label{claim:approximation-vector}
% There is a deterministic algorithm inputs \(x_i,x_k\) and outputs \(\widehat{y_{ik}}\) \(\theta\)-approximating the exact direction \( y_{ik} \)  for all \(i\ne k\) where \(\theta=\frac{\eta}{128(1+ d)}\). Moreover, it can compute all  \(\widehat{y_{ik}}:i \ne k\) with runtime \(n^2\operatorname{poly}(d,B,\log(1/\eta))\).
There is a deterministic algorithm that, given two distinct terminals
\(x_i,x_k\in\mathbb Q^d\), outputs a rational vector
\(\widehat y_{ik}\in\mathbb Q^d\) satisfying
\[
    \norm{\widehat y_{ik}-y_{ik}}\leq\theta,
    \qquad
    y_{ik}=\frac{x_i-x_k}{\norm{x_i-x_k}},
    \qquad
    \theta=\frac{\eta}{128(d+1)}.
\]
Moreover, all \(n(n-1)\) approximate directions can be computed in
\(
n^2\operatorname{poly}
       \bigl(d,B,\log(1/\eta)\bigr)
\)
bit operations.
\end{claim}
\begin{proof}
    For each pair \(i\ne k\), the exact direction
\(
    y_{ik}=\frac{x_i-x_k}{\norm{x_i-x_k}}
\)
may have irrational coordinates, even though the terminals are rational.
We replace it by a rational vector close to \(y_{ik}\).  Compute a
rational upper approximation \(u_{ik}\) to the distance such that
\(
    \norm{x_i-x_k}\le u_{ik}
       \le (1+\theta)\norm{x_i-x_k}.
\)
Such an upper approximation can be obtained by integer square-root
arithmetic after sufficient binary scaling, since the upper bound for the height of \(\|x_i-x_k\|^2\) and \(\theta\) is \(\operatorname{poly} (B, d,\log (1/\eta)) \), we can achieve the approximation in time \(\operatorname{poly} (B, d,\log (1/\eta)) \) to get \(u_{ik}\), see Appendix~\ref{approx:root} for detail.  Define
\(
    \widehat y_{ik}=\frac{x_i-x_k}{u_{ik}}\in\mathbb{Q}^d.
\)
Then \(\norm{\widehat y_{ik}}\le1\) and
\(
    \norm{\widehat y_{ik}-y_{ik}}
       =1-\frac{\norm{x_i-x_k}}{u_{ik}}
       \le\theta.
\)
Compute \(\|x_i-x_k\|^2\) with time \(\operatorname{poly}(d,B)\) and \(u_{ik}\) with runtime  \(\operatorname{poly} (B, d,\log (1/\eta)) \), thus we can obtain one \(\widehat{y_{ik}}\) with time \(\operatorname{poly} (B, d,\log (1/\eta)) \). All together for \(n(n-1)\) pairs, \(n^2\operatorname{poly} (B, d,\log (1/\eta)) \) time suffices.
\end{proof}

Next, we will show that if a linear map has small convex hull distortion on these rational-approximate vertices, then it also does on the real vertices.
\begin{definition}[Convex hull distortion]
    For a linear map \(A\) and a set \(Y\) containing finite points, define
\(
    \operatorname{chd}_{Y}(A)
       =\sup_{z\in\operatorname{conv}(Y)}
          \big|\norm{Az}-\norm z\big|.
\)
\end{definition}

Informally, if \(\widehat Y\) approximate \(Y\) point by point, then \(\operatorname{chd}_{\widehat Y}\) and \(\operatorname{chd}_{Y}\) differ not much.

\begin{claim}\label{claim:approximation-chd}
For any two finite sets \(Y=\{y_j:j\in J\}\) and \(\widehat Y=\{\widehat y_j:j\in J\}\) with \(\norm{y_j-\widehat y_j}\le\theta\), then 
\(
    \operatorname{chd}_{Y}(A)
       \le \operatorname{chd}_{\widehat Y}(A)
          +(\norm{A}_{\op}+1)\theta.
\)
\end{claim}
\begin{proof}
For each \(v\) in the convex hull of \(Y\), write in the linear combination form \(v=\sum_j \alpha_j y_j\) where \(\sum \alpha_j= 1 \) and \(\alpha_j\ge 0.\)
It corresponds to a point \(\widehat v\in \operatorname{conv}(\widehat Y)\) as \(\widehat v=\sum_j \alpha_j \widehat{y_j}.\)
\begin{align*}
 \big| \|Av\|-\|v\| \big|  &\le \big| \|A\widehat v\| - \|\widehat v\|  \big| +\big| \|\widehat v\|-\|v\| \big| +\| A(v-\widehat v) \| \\ 
 & \le \big| \|A\widehat v\|-\|\widehat v\|\big|+(\norm{A}_{\op} +1)\theta  \\
 & \le \operatorname{chd}_{\widehat Y}(A) +(\norm{A}_{\op}+1)\theta.
\end{align*} 
\end{proof}

For the linear map used in the construction, its matrix representation is actually the same as Lemma~\ref{lem:signing}, namely
\(A=\Sigma/\sqrt m\) where matrix \(\Sigma=\{\pm 1\}^{m\times d}\), its Frobenius norm satisfies
\(\norm{A}_F=\sqrt d\), hence \(\norm{A}_{\op}\le\sqrt d\).

\subsection{Rational test tolerances and the signing algorithm}
We will develop the bit version of Lemma~\ref{lem:signing}, which states a procedure of computing the sign pattern deterministically and efficiently. Moreover, this map
has small convex hull distortion on the subtractions of terminals.
Define \(Y_k=\{\pm \frac{x_i-x_k}{\norm{x_i-x_k}}:i\ne k\}\) and implement Claim~\ref{claim:approximation-vector} with approximation error \(\theta=\frac{\eta}{128(d+1)}\) directly to  vectors in \(Y_k\) and all \(k\), output corresponding \(\widehat Y_k\). For every nonzero rational average \(z\in E_s(\widehat Y_k)\) as defined in lemma~\ref{lem:certificate}, each \(z\in E_s(\widehat Y_k)\) with 
\begin{align}\label{eq:ht_z_upperbound}
    \opht(z)\le O(s(Bd+\log d+\log \frac 1 \eta)+\log s)=O(sBd+s\log \frac 1 \eta),
\end{align} which is the upper bound for each of the coordinate of \(z\).
The empirical averages of the rational vectors in \(\widehat Y_k\) are
rational.  To keep every test tolerance rational as well, write the sample size as \(1\le s \le S\), here \(2\le S\le \eta^{-2}\) is the largest sample size. Set
\begin{align}
    \label{eq:finite-bit-parameter}
    \rho_s=\lfloor \sqrt s\rfloor,
    \qquad
    \gamma=\eta/4,
    \qquad
    \delta_s=\frac18\min\{\gamma\rho_s,\gamma^2S\},
    \qquad
    m= \left\lceil \frac{1024\gamma^{-4}}{S} \log\bigl(32n(n-1)\bigr) \right\rceil.
\end{align}
The upper bound for its height is given by 
\begin{align}\label{eq:upperbound-ht-delta}
    \opht(\delta_s)\le O(B_\varepsilon+\log S).
\end{align}
These tolerances
are no larger than those required by the empirical-average certificate in Lemma~\ref{lem:certificate}.
Our goal is then to compute the sign pattern of \(A\) so that
\begin{align}\label{eq:target-bit}
    \left|\norm{Az}^2-\norm z^2\right|
       \le \delta_s\norm z^2, \forall 1\le s \le S ;\forall k\in[n],\forall z\in E_s(\widehat Y_k)\setminus \{\mathbf 0\}.
\end{align}
The number of objects is no more than
\(
    L\le n\sum_{1\le s\le S}
           (2n-2)^s.
\)
It handles a nonzero, non-unit rational vector directly; it does not
need to represent \(z/\norm z\) exactly.

We next explain why the signing choices can be made using finite
precision. It is similar to Lemma~\ref{lem:evaluation}, except during the evaluation, we write intermediate quantities in the potential evaluation in rational quotient form and estimate on the sum of potential with high precision. 
\begin{lemma}[Efficient evaluation-bit version]\label{lem:evaluation-bit-version}
 With input list \( \mathcal L=\bigcup_{1\le s\le S}\{(z,\delta_s): z\in E_s(\widehat Y_k)\setminus \{\mathbf 0\}, k\in [n] \} \) and height upper bound \eqref{eq:ht_z_upperbound} and \eqref{eq:upperbound-ht-delta}, there is a deterministic algorithm output a matrix \(A\) satisfying \eqref{eq:target-bit}
 within time \(n^{O(S)}\operatorname{poly}\big (m,d,B,B_\varepsilon,\log \frac 1 \eta,S \big).\)
\end{lemma}
\begin{proof}
Enumerate the rational test list as
\(
    \mathcal L
       =\{(z_j,\delta_j)\}_{j=1}^L,
\)
The proof follows the real-arithmetic construction in
Lemma~\ref{lem:evaluation}.  We use exactly the same 
potentials and the same order for fixing the entries of the sign
matrix.  The additional issue is that these potentials must now be
evaluated using finite-precision rational arithmetic.

For every \(j\in[L]\), put
\[
    R_j=\norm{z_j}^2=\sum_{k=1}^d z_j[k]^2,
    \qquad
    t_{j,k}=\frac{z_j[k]^2}{R_j}.
\]
Both quantities are rational, \(R_j\) is positive, and
\(
    \sum_{k=1}^d t_{j,k}=1.
\)
Conceptually, the corresponding unit vector is
\(
    v_j=\frac{z_j}{\sqrt{R_j}},
\)
But the algorithm never needs to represent \(v_j\) explicitly.  Indeed,
the entries of
\(
    B'_{v_j}=v_jv_j^\top-\operatorname{diag}
       \bigl(v_j[1]^2,\ldots,v_j[d]^2\bigr)
\)
are rational because
\(
    v_j[k]v_j[k']
       =\frac{z_j[k]z_j[k']}{R_j}.
\)

As in Lemma~\ref{lem:evaluation}, define
\(
    \lambda_j
       =\frac{m\delta_j}{2(1+\delta_j)},
    \alpha_j^\pm
       =\pm\frac{\lambda_j}{m}
       =\pm\frac{\delta_j}{2(1+\delta_j)}.
\)
We also use \(\alpha_j\) to denote this figure when the sign is clear from context.
For a partial assignment \(\sigma\), the two potentials associated
with index \(j\) are
\(
    \Psi_j^\pm(\sigma)
       =
       e^{-\lambda_j\delta_j}
       \mathbb E
       \exp\left(
          \pm\lambda_j
          g(\sigma)^\top B_{v_j}g(\sigma)
       \right),
\) where \(B_{v_j}=\frac{1}{m}I_m\otimes B'_{v_j}\) and \(g(\sigma)\) is a random vector that accords with \(\sigma\)
in the coresponding coordinates and follows independent standard Gaussian distribution in other coordinates.
The total potential remains
\(
    \Phi(\sigma)
       =
       \sum_{j=1}^L
       \bigl(
          \Psi_j^+(\sigma)+\Psi_j^-(\sigma)
       \bigr).
\)

Fix a row \(\ell\in[m]\), and let \(P_\ell\) and \(U_\ell\) denote its
assigned and unassigned coordinates, respectively.  Instead of the
possibly irrational quantity
\(
    p_{j,\ell}
       =\sum_{k\in P_\ell}
          \sigma_{\ell,k}v_j[k],
\)
we maintain the rational quantity
\[
    \widehat p_{j,\ell}
       =
       \sum_{k\in P_\ell}
          \sigma_{\ell,k}z_j[k]
    \qquad
    c_{j,\ell}
       =
       \frac{\widehat p_{j,\ell}^2}{R_j},
    \qquad
    a_{j,\ell}
       =
       \sum_{k\in P_\ell}t_{j,k}.
\]
Then
\(
    p_{j,\ell}^2
       =
       \frac{\widehat p_{j,\ell}^2}{R_j}
\) is rational, and both \(c_{j,\ell}\) and \(a_{j,\ell}\) are rational.  Moreover,
\(
    0\leq a_{j,\ell}\leq1.
\)
By the Cauchy--Schwarz inequality,
\(
    \widehat p_{j,\ell}^2
       \leq
       |P_\ell|
       \sum_{k\in P_\ell}z_j[k]^2
       \leq dR_j,
\)
and consequently
\begin{equation}\label{eq:bit-c-bound}
    0\leq c_{j,\ell}\leq d.
\end{equation}

For each choice of sign in the potential, define
\begin{align}
    M_{j,\ell}^\pm
       &=
       \prod_{k\in U_\ell}
       \left(1+2\alpha_j^\pm t_{j,k}\right),
       \notag\\
    T_{j,\ell}^\pm
       &=
       \sum_{k\in U_\ell}
       \frac{t_{j,k}}
            {1+2\alpha_j^\pm t_{j,k}},
       \notag\\
    J_{j,\ell}^\pm
       &=
       1-2\alpha_j^\pm T_{j,\ell}^\pm.
    \label{eq:bit-MTJ}
\end{align}
These are precisely the quantities
\(M_{j,\ell}^{\pm},T_{j,\ell}^{\pm},J_{j,\ell}^{\pm}\) from the
proof of Lemma~\ref{lem:evaluation}, written in terms of the rational
coordinates \(t_{j,k}=v_j[k]^2\).

Substituting
\(
    p_{j,\ell}^2=c_{j,\ell}
\)
into \eqref{eq:framework-row-factor}, the row factor becomes
\begin{equation}\label{eq:bit-row-factor-compatible}
    R_{j,\ell}^\pm(\sigma)
       =
       \bigl(
          M_{j,\ell}^\pm J_{j,\ell}^\pm
       \bigr)^{-1/2}
       \exp\left(
          \frac{\alpha_j^\pm c_{j,\ell}}
               {J_{j,\ell}^\pm}
          -\alpha_j^\pm a_{j,\ell}
       \right).
\end{equation}
Therefore, exactly as in \eqref{eq:framework-product},
\[
    \Psi_j^\pm(\sigma)
       =
       e^{-\lambda_j\delta_j}
       \prod_{\ell=1}^m
       R_{j,\ell}^\pm(\sigma).
\]
Equivalently,
\begin{equation}\label{eq:bit-potential-compatible}
    \Psi_j^\pm(\sigma)
       =
       \frac{\exp(X_j^\pm)}{\sqrt{Q_j^\pm}},
\end{equation}
where
\begin{align}
    X_j^\pm
       =
       -\lambda_j\delta_j
       +
       \sum_{\ell=1}^m
       \left(
          \frac{\alpha_j^\pm c_{j,\ell}}
               {J_{j,\ell}^\pm}
          -\alpha_j^\pm a_{j,\ell}
       \right),\qquad
    Q_j^\pm
       =
       \prod_{\ell=1}^m
       M_{j,\ell}^\pm J_{j,\ell}^\pm.
    \label{eq:bit-XQ-compatible}
\end{align}
Thus the only nonrational operations needed to evaluate a potential
are the exponential and square root in
\eqref{eq:bit-potential-compatible}; their arguments
\(X_j^\pm\) and \(Q_j^\pm\) are rational.

We next bound the heights of these rational arguments.  Let
\[
    H_z
       =
       \max_{j\in[L]}\opht(z_j),
    \qquad
    H_\delta
       =
       \max_{j\in[L]}\opht(\delta_j).
\]
By \eqref{eq:ht_z_upperbound} and
\eqref{eq:upperbound-ht-delta}, we have 
\begin{align}
    \label{eq:upper-height-z-delta}
    H_z
       =
       O\left(
          SBd+S\log\frac1\eta
       \right),
    \qquad
    H_\delta
       =
       O(B_\varepsilon+\log S).
\end{align}
Standard height estimates for rational sums, products, and quotients
give
\[
    \opht(R_j),\quad
    \opht(t_{j,k}),\quad
    \opht(\widehat p_{j,\ell}),\quad
    \opht(c_{j,\ell}),\quad
    \opht(a_{j,\ell})
       =
       O(dH_z+\log d).
\]
Applying the same estimates to \eqref{eq:bit-MTJ}, we obtain
\[
    \opht(M_{j,\ell}^\pm),\quad
    \opht(T_{j,\ell}^\pm),\quad
    \opht(J_{j,\ell}^\pm)
       =
       O\left(
          d\bigl(dH_z+H_\delta+\log(md)\bigr)
       \right).
\]
Finally, \eqref{eq:bit-XQ-compatible} gives
\begin{equation}\label{eq:bit-compatible-height}
    \opht(X_j^\pm),\quad
    \opht(Q_j^\pm)
       =
       O\left(
          md\bigl(dH_z+H_\delta+\log(md)\bigr)
       \right).
\end{equation}
Hence all rational arguments used by the potential evaluation have
bit length  
\(
   \operatorname{poly}( m, d, B, B_\varepsilon,S).
\)

We also record bounds on their magnitudes.  Since
\(0<\delta_j\leq1\),
\(
    |\alpha_j^\pm|\leq\frac14.
\)
For the positive potential,
\(
    T_{j,\ell}^+\leq1
\) gives
\(
    \frac12\leq J_{j,\ell}^+\leq1.
\)
For the negative potential, each denominator in \(T_{j,\ell}^-\) is
at least \(1/2\), and therefore
\(
    T_{j,\ell}^-\leq2,
\) this implies
\(    
    1\leq J_{j,\ell}^-\leq2.
\)
Thus, for both signs,
\begin{equation}\label{eq:bit-compatible-J-bound}
    \frac12\leq J_{j,\ell}^\pm\leq2,
    \qquad
    Q_j^\pm>0.
\end{equation}
Combining \eqref{eq:bit-c-bound} and
\eqref{eq:bit-compatible-J-bound} gives the sufficient estimate
\(
    |X_j^\pm|\leq md.
\)

By Appendix~\ref{app:rational-approximation-primitives}, the value
\(
    \frac{\exp(X_j^\pm)}{\sqrt{Q_j^\pm}}
\)
can be approximated to absolute error at most \(2^{-q}\) in time
\(
    \operatorname{poly}
    \left(
       m,d,H_z,H_\delta,q
    \right).
\)
The height bound \eqref{eq:bit-compatible-height} controls the binary
lengths of the rational arguments, while
\(|X_j^\pm|\leq md\) controls the range of the exponential.
The positivity and height of \(Q_j^\pm\) provide the separation from
zero required for the square-root approximation and the final
division.

We now implement the same candidate comparison as in
\eqref{eq:framework-candidate-total}.  There are \(md\) entries of the
sign matrix to fix.  In every round, and for each candidate
\(s\in\{+1,-1\}\), approximate each of the \(2L\) potentials to
absolute error at most
\(
    \tau=\frac{1}{64mdL}.
\)
It suffices to use
\(
    q
       =
       \left\lceil
          \log_2(64mdL)
       \right\rceil.
\)
The computed value of either candidate total then differs from its
exact value by at most
\(
    2L\tau=\frac{1}{32md}.
\)

Let \(\Phi(\sigma^{(+1)})\) and
\(\Phi(\sigma^{(-1)})\) be the two exact candidate totals.
The inequality \eqref{eq:conditional-average} implies
\(
    \frac{
       \Phi(\sigma^{(+1)})
       +
       \Phi(\sigma^{(-1)})
    }{2}
       \leq
       \Phi(\sigma).
\)
Thus at least one exact candidate total is no larger than
\(\Phi(\sigma)\).  If we choose the candidate having the smaller
computed total, its exact value is at most
\(
    \Phi(\sigma)+\frac{1}{16md}.
\)
Therefore, the exact total potential increases by at most
\(1/(16md)\) in one round and by at most \(1/16\) over all \(md\)
rounds.

The choice of \(m\) and the tolerances \(\delta_s\) in \eqref{eq:finite-bit-parameter} gives
\(
    \Phi(\varnothing)
       \leq
       \sum_{j=1}^L
       2\exp(- {m\delta_j^2}/{8})
       <\frac14.
\)
Consequently, the final exact potential satisfies
\(
    \Phi(\sigma_{\mathrm{final}})
       <
       \frac14+\frac1{16}
       =
       \frac5{16}
       <1.
\)
If some test \((z_j,\delta_j)\) were violated, one of
\(\Psi_j^+(\sigma_{\mathrm{final}})\) and
\(\Psi_j^-(\sigma_{\mathrm{final}})\) would be at least one.
This would contradict
\(\Phi(\sigma_{\mathrm{final}})<1\).  Hence
\[
    \left|
       \norm{Az_j}^2-\norm{z_j}^2
    \right|
       \leq
       \delta_j\norm{z_j}^2
    \qquad
    (j\in[L]).
\]

It remains to discuss the updates and the bit complexity.  Suppose
that the next entry to be fixed is \(\sigma_{\ell,k}\), and consider
a candidate value \(s\in\{+1,-1\}\).  The rational row quantities are
updated by
\begin{align}
    \widehat p_{j,\ell}^{(s)}
       &=
       \widehat p_{j,\ell}
       +s z_j[k],
    &
    a_{j,\ell}^{(s)}
       &=
       a_{j,\ell}+t_{j,k},
       \notag\\
    c_{j,\ell}^{(s)}
       &=
       \frac{
          \bigl(\widehat p_{j,\ell}^{(s)}\bigr)^2
       }{R_j},
       \notag\\
    M_{j,\ell}^{\pm,(s)}
       &=
       \frac{M_{j,\ell}^\pm}
            {1+2\alpha_j^\pm t_{j,k}},
    &
    T_{j,\ell}^{\pm,(s)}
       &=
       T_{j,\ell}^\pm
       -
       \frac{t_{j,k}}
            {1+2\alpha_j^\pm t_{j,k}},
       \notag\\
    J_{j,\ell}^{\pm,(s)}
       &=
       J_{j,\ell}^\pm
       +
       \frac{2\alpha_j^\pm t_{j,k}}
            {1+2\alpha_j^\pm t_{j,k}}.
    \label{eq:bit-compatible-update}
\end{align}
These are the rational counterparts of the update formulas
\eqref{eq:update}.  
% Substituting the candidate quantities into
% \eqref{eq:bit-row-factor-compatible} gives
% \(R_{j,\ell}^\pm(\sigma^{(s)})\), and all other row factors remain
% unchanged.  Thus the candidate potential is updated exactly as in
% \eqref{eq:framework-ratio-update}, and the candidate total is formed
% as in \eqref{eq:framework-candidate-total}.

All exact rational states have polynomial height by
\eqref{eq:bit-compatible-height}.  In each of the \(md\) rounds,
evaluating the candidate potentials for all \(L\) tests requires
\(
    L\,
    \operatorname{poly}
    \left(
       m,d,H_z,H_\delta,\log L
    \right)
\)
bit operations.  Absorbing the \(md\) rounds into the polynomial
factor, the total running time is
\(
    L\,
    \operatorname{poly}
    \left(
       m,d,H_z,H_\delta,\log L
    \right).
\)
Finally, substituting the height bounds above with \eqref{eq:upper-height-z-delta} and using
\(L=n^{O(S)}\) gives the claimed runtime:
\[
    n^{O(S)}
    \operatorname{poly}
    \left(
       m,d,B,B_\varepsilon,S,
       \log\frac1\eta
    \right).
\] 
\end{proof}

As a consequence, 
% take set \(Y=\{y_{ik}:i\ne k;  i,k\in[n]\}=\{\frac{x_i-x_k}{\norm{x_i-x_k}}:i\ne k;  i,k\in[n]\}\) and \(\widehat Y=\{\widehat y_{ik}:i\ne k;  i,k\in[n]\}\) as defined in Claim~\ref{claim:approximation-vector}, 
the above linear map \(A\) has small distortion on set \(Y_k\) for all \(k\in[n]\).
\begin{corollary}\label{cor:convex-hull-ensure}
Let \(A\) be the linear map computed in Lemma~\ref{lem:evaluation-bit-version}, then \(\operatorname{chd}_{Y_k}(A)\le \frac 38 \eta.\)
\end{corollary}
\begin{proof}
By Lemma~\ref{lem:certificate}, \(\operatorname{chd}_{\widehat Y_k}(A)\le \gamma=\eta/4\).
By Claim~\ref{claim:approximation-chd}, 
\[
\operatorname{chd}_{Y_k}(A)\le\operatorname{chd}_{\widehat Y_k}(A) +(\|A\|_{\operatorname{op}}+1)\theta \le \frac{\eta}{4}+ \frac{(1+\sqrt d)\eta}{128(d+1)} < \frac 38 \eta . 
\]
\end{proof}

\subsection{Finite-precision query evaluation}
In this part, we will compute the vector whose correlation with the projected image of terminal subtractions is close to that in the original space in Lemma~\ref{lem:correlation}, following the subgradient descent procedure in Lemma~\ref{lem:query-subgradient}.

The output of the signing procedure in the previous subsection is a sign matrix \(\Sigma\), and
\(A=\Sigma/\sqrt m\).  The terminal images and the query vector require
square roots, so we compute rational approximations to those quantities
rather than store irrational coordinates.  Squared distances between
rational input points are rational and can be compared exactly; hence a
closest terminal can be selected deterministically, with ties broken by
the smallest index. Similar to Lemma~\ref{lem:query-subgradient}, we illustrate the procedure dealing with rational vectors and get the desired vector.

For \(q\notin X\), let \(x_k\) be the selected closest terminal.  The
vectors and scalars in the query optimization problem are
\(
    a_i=\frac{A(x_i-x_k)}{\norm{x_i-x_k}}
    \text{ and }
    c_i=\frac{\ip{q-x_k}{x_i-x_k}}
                {\norm{q-x_k}\norm{x_i-x_k}}.
\)
They contain square roots in their denominators.  Because distinct rational
points of bounded bit length have a nonzero squared distance bounded
below by \(2^{-\operatorname{poly}(d,B)}\), and a nonterminal rational
query of bit length at most \(B_q\) has
\(\norm{q-x_k}^2\ge2^{-\operatorname{poly}(d,B,B_q)}\), all required
roots and divisions can be approximated to absolute vector error
\begin{align}\label{eq:approx-vector-and-scaler}
    \norm{\widehat a_i-a_i}\le\frac{\eta}{64},
    \qquad
    |\widehat c_i-c_i|\le\frac{\eta}{64}
\end{align}
using a number of bits polynomial in \(d,B,B_q,\log(1/\eta)\).
We can also compute all \(\widehat a_i,\widehat c_i\) in time \(\operatorname{poly}(d,B,B_q,\log(1/\eta))\).
This also gives \(\norm{\widehat a_i}\le \norm{a_i}+\norm{\widehat a_i-a_i}\le\frac{\eta}{64}+\sqrt{1+\delta_1} <2 \). Follow \eqref{eq:query-subgradient-objective}, let
\[
    f(w)=\max_{i\ne k}|\ip{w}{a_i}-c_i|,
    \qquad
    \widehat f(w)=
       \max_{i\ne k}|\ip{w}{\widehat a_i}-\widehat c_i|.
\]
We claim there is a \(w\) whose correlation with rational vectors \(\widehat a_i\) is close to \(\widehat c_i.\)
\begin{claim}\label{claim:min-hatf}
    \(\min_{w\in B_2^m} \widehat f(w) \le \frac{13}{32}\eta.\)
\end{claim}
\begin{proof}
Since \(\widehat a_i, \widehat c_i\) approximate \(a_i,c_i\) well respectively, thus for every \(w\in B_2^m\),
\[
\big| |\ip{w}{a_i}-c_i|-|\ip{w}{\widehat a_i}-\widehat c_i|\big |
\le |\ip{w}{a_i}-c_i-\ip{w}{\widehat a_i}+\widehat c_i| 
\le \|w\|\|a_i-\widehat a_i\|+|c_i-\widehat c_i|\le \frac{\eta}{32},
\]
hence
\(
    |f(w)-\widehat f(w)|
       \le \frac{\eta}{32}.
\)
 Corollary~\ref{cor:convex-hull-ensure} together with Lemma~\ref{lem:correlation} imply
\(\min_{w\in B_2^m}f(w)\le\frac 38 \eta \); consequently
\(\min_{w\in B_2^m}\widehat f(w)\le\frac 38 \eta +\frac \eta{32} \le \frac{13}{32}\eta\).
\end{proof}

We implement the projection used below by rational arithmetic.  Put
\(\xi=\eta^2/1024\).  For a rational vector \(v\in\mathbb{Q}^m\), compute
\(R_v=\sum_{j=1}^m v_j^2\) and compare it with \(1\) exactly.  If
\(R_v\le1\), set \(r_v=1\).  Otherwise, compute a rational upper
approximation satisfying
\(
    \sqrt{R_v}\le r_v\le(1+\xi/4)\sqrt{R_v}.
\)
Let \(y_v=v/r_v\), choose an integer \(N\) such that
\(\sqrt m\,2^{-N}\le\xi/4\), and round each coordinate of \(y_v\) toward
zero on the grid \(2^{-N}\mathbb{Z}\):
\begin{align}\label{eq:modify-projection}
    {\Pi}(v)_j
       =\operatorname{sgn}((y_v)_j)\,2^{-N}
          \bigl\lfloor 2^N|(y_v)_j|\bigr\rfloor,
     j\in[m].
\end{align}
We claim our \(\Pi(v)\) approximates \(\operatorname{proj}(v)\) well.
\begin{claim}\label{claim:pi-proj-approx}
    \(\|\Pi(v)-\operatorname{proj}(v)\|\le \xi.\)
\end{claim}
\begin{proof}
The upper approximation ensures \(\norm{y}\le1\), and coordinatewise
rounding toward zero ensures \(\Pi(v)\in B_2^m\).
\[
 \|\Pi(v)-\operatorname{proj}(v)\| \le  \|\Pi(v)-y_v\|+ \| y_v- \operatorname{proj}(v)\| \le \frac{\sqrt m}{2^N}+ 1-\frac{\sqrt{R_v}}{r_v} <\xi.
\]
\end{proof} 

The square-root approximation and the coordinate rounding take time
polynomial in the bit lengths of \(v\) and \(\xi\), and in \(m\).
Moreover, \(N=O(\log m+\log(1/\eta))\), so each output coordinate can be written as a rational number of height at most \(N\).  Applying this rounding at every
iteration keeps the bit lengths of the iterates uniformly bounded. We can directly apply Lemma~\ref{lem:query-subgradient} as following except using \(\Pi(v)\) to take place of \(\operatorname{proj}(v)\):

\begin{lemma}[Deterministic approximate correlation-finite bit]
\label{lem:query-subgradient-bit}
Let $0<\eta\le1/2$, set $h=\eta/32$ and
$T=\lceil 256/\eta^2\rceil$.  
There is a deterministic algorithm that
takes \(\{\widehat a_i,\widehat c_i:i\ne k\}\) in \eqref{eq:approx-vector-and-scaler} as inputs and
returns a vector
$w\in B_2^m$ with $f(w)\le \eta$ within $T$ iterations. 
Moreover, the runtime is within 
\(
    \operatorname{poly}\bigl(n,m,d,B,B_q,1/\eta \bigr).
\)
\end{lemma}

\begin{proof}
    Initialize \(w_0=0\), and run projected subgradient descent on
\(\widehat f\) with rational step size \(h=\eta/32\) for
\(T=\lceil256/\eta^2\rceil\) iterations.  At iteration \(t\), let
\(i_t\) be the smallest index attaining the maximum in
\(\widehat f(w_t)\), and set
\[
    g_t=
    \begin{cases}
       \operatorname{sgn}\!\left(
          \ip{w_t}{\widehat a_{i_t}}-\widehat c_{i_t}
       \right)\widehat a_{i_t},
          &\widehat f(w_t)>0,\\
       0, &\widehat f(w_t)=0.
    \end{cases}
\]
By construction,
\(
    \norm{g_t}\leq\norm{\widehat a_{i_t}}\leq2.
\)
Moreover, Claim~\ref{claim:subgradient-of-f} implies that
for every
\(u\in B_2^m\),
\(
    \widehat f(u)-\widehat f(w_t)
       \geq \ip{g_t}{u-w_t}.
\)
Update \(w_{t+1}={\Pi}(w_t-hg_t)\) as defined in \eqref{eq:modify-projection}.  The rounded
projection keeps every iterate in \(B_2^m\).  Let
\(w_*\in\operatorname*{argmin}_{u\in B_2^m}\widehat f(u)\), and write
\(p_t=\operatorname{proj}_{B_2^m}(w_t-hg_t)\).  
By Claim~\ref{claim:pi-proj-approx},
\(\norm{w_{t+1}-p_t}<\xi\). Both \(p_t\) and \(w_*\) lie in the unit
ball, which gives \(\|p_t-w_*\|\le 2\). Together with \(\xi\leq1\), we have
\begin{align*}
    \norm{w_{t+1}-w_*}^2
    =\|w_{t+1}-p_t+p_t-w_*\|^2
    \leq \norm{p_t-w_*}^2
       +2\xi\norm{p_t-w_*}+\xi^2
     \leq \norm{p_t-w_*}^2+5\xi.
\end{align*}
By Lemma~\ref{lem:proj_non_expansive}, the Euclidean projection is nonexpansive, thus
\[
    \norm{p_t-w_*}=\|\operatorname{proj}(w_t-hg_t)-\operatorname{proj}(w_*) \| \leq\norm{w_t-hg_t-w_*}.
\]
Expanding the square on the right and using the subgradient inequality gives
\begin{align*}
    \norm{w_{t+1}-w_*}^2
    &\leq \norm{w_t-w_*}^2+h^2\norm{g_t}^2
       -2h\ip{g_t}{w_t-w_*}+5\xi\\
    &\leq \norm{w_t-w_*}^2+4h^2+5\xi
       -2h\bigl(\widehat f(w_t)-\widehat f(w_*)\bigr).
\end{align*}
Summing this inequality over \(0\leq t<T\) gives 
\[
2h\sum_{t=0}^{T-1}(\widehat f(w_t)-\widehat f(w_*)) \le \|w_0-w_*\|^2-\|w_T-w_*\|^2+4Th^2+5T\xi.
\]using
\(\norm{w_0-w_*}^2\leq1\), and discarding the nonnegative final
distance yields
\begin{align*}
    \min_{0\leq t<T}\widehat f(w_t)-\widehat f(w_*)
    &\leq \frac{1}{T}\sum_{t=0}^{T-1}
       \bigl(\widehat f(w_t)-\widehat f(w_*)\bigr)\\
    &\leq \frac{1}{2hT}+\frac{5\xi+4h^2}{2h}\\
    &\leq \frac{\eta}{16}+\frac{9\eta}{64}
       =\frac{13\eta}{64}.
\end{align*}
All values \(\widehat f(w_t)\) are rational and can be compared exactly.
Return the $w_t$ whose $t$ minimizes $\widehat f(w_t)-\widehat f(w_*)$, breaking ties by choosing the smallest index. Since
\(\widehat f(w_*)\leq 13\eta/32\) by Claim~\ref{claim:min-hatf} and
\(\lvert f(w)-\widehat f(w)\rvert\leq\eta/32\), we obtain
\(
    f(w)
       <\frac{13\eta}{32}+\frac{13\eta}{64}+\frac{\eta}{32}
       <\eta.
\)
 % After compute all \(\widehat a_i,\widehat c_i\) in \(\operatorname{poly}(n,B,B_q,\log\frac 1 \eta)\) time, 

 Now we consider time complexity.
Each iteration of the gradient descent evaluates $n-1$ inner products in $\Q^m$ to compute $\widehat f(w)$, 
all the coordinates are rational with height at most \(\operatorname{poly}(d,m,B,B_q,\log \frac 1 \eta)\).
Afterwards, the procedure
identifies
$i_t$, and projects one vector, apply the \(\Pi\) rounding.
These cost \(\operatorname{poly}(n,d,m,B,B_q,\log \frac 1 \eta)\) time in total.
Since there are $T=O(\eta^{-2})$ iterations, the claimed operation count 
\(\operatorname{poly}\bigl(n,m,d,B,B_q,1/\eta \bigr)\) follows.
\end{proof}

\subsection{Construction of the embedding}
In this part, we will prove the main theorem~\ref{thm:main-result-bit} and Corollary~\ref{cor:main-result-bit}.
We will complete the construction and convert the resulting real-valued
embedding into a rational one.  To ensure that the terminal embeddings are
rational, we impose the harmless additional requirement that \(m\) be a
perfect square.  More precisely, we choose \(m_0\) to be
the smallest perfect square satisfying \(m_0 \geq m\), where \(m\) is the parameter defined in \eqref{eq:finite-bit-parameter}.  Then
\(
    m_0\leq \bigl(\sqrt{m}+1\bigr)^2=O(m),
\)
so this modification does not change the asymptotic target dimension.
Moreover, \(\sqrt {m_0}\) is an integer, and hence
\(
    A=\frac{\Sigma}{\sqrt {m_0}}
\)
is a rational matrix.
Afterwards, we will neglect the subscript and use \(m\) to denote this square \(m_0\).

\paragraph{Final construction}
With inputs \(\{(x_i,x_k):i\ne k\}\), call Claim~\ref{claim:approximation-vector} directly, we obtain \(\widehat y_{ik}\).
Define \(\widehat Y_k=\{\pm \widehat y_{ik}:i\ne k\}\), fix a constant \(2\le S\le \eta^{-2}\), where \(\eta=\frac{\varepsilon}{12}\), construct list \(\mathcal L=\bigcup_{1\le s\le S}\{(z,\delta_s): z\in E_s(\widehat Y_k)\setminus \{\mathbf 0\} , k\in [n] \}\) where \(\delta_s\) is defined in \eqref{eq:finite-bit-parameter}. Call Lemma~\ref{lem:evaluation-bit-version} with inputs \(\mathcal L\), we will obtain the good map \(A\).
We then compute the pairs \(\widehat a_{ik}\) such that \(  \|\widehat a_{ik}-\frac{A(x_i-x_k)}{\|x_i-x_k\|}\|\le \frac{\eta}{64}\) by Appendix~\ref{approx:root}, thus finish the preprocessing part.

For every terminal \(x_i\in X\), define
\(
    F(x_i)=\bigl(A(x_i-x_1),0\bigr)\in\mathbb{Q}^{m+1}.
\)
For a query \(q\notin X\) with height \(B_q\).  Choose a terminal
\(x_k\) such that \(\|q-x_k\|\) is the smallest, breaking ties by the smallest index, and put
\(
    \rho=\norm{q-x_k}.
\)
Compute \(\widehat c_i\) such that \(|\widehat c_i-\frac{\ip{q-x_k}{x_i-x_k}}{\norm{q-x_k}\norm{x_i-x_k}}|\le \frac{\eta}{64}.\)
Then implement Lemma~\ref{lem:query-subgradient-bit} with inputs \(\{(\widehat a_{ik},\widehat c_i):i\ne k\}\) getting the desired vector \(w\). 
We first define the unrounded, real-valued image of \(q\) by
\(
    F(q)
    =
    \left(
        A(x_k-x_1)+\rho w,\,
        \rho\sqrt{1-\norm{w}^2}
    \right)
    \in\mathbb{R}^{m+1}.
\)
Let
\(
    \Delta=2^{-(B+B_q)},
\)
and choose the smallest nonnegative integer \(p\) satisfying
\(
    (m+1)2^{-p}
       \leq \frac{\varepsilon\Delta}{100}.
\)
We then define the finite-bit output \(\widehat F(q)\) as below:
compute each coordinate of \(F(q)\) with precision \(2^{-(p+2)}\),
then round each
coordinate to its nearest point in
\(2^{-p}\mathbb{Z}\), breaking ties toward zero. 
While for terminals, \(\widehat F\) is the same as \(F\).

\(\widehat F\) is our final construction of terminal embedding. We then establish that the construction is
well-defined and analyze its properties.

The returned \(w\) is in the unit ball, thus \(F\) is well-defined. We
first verify for intermediate image \(F\), the distance is preserved well.
\begin{claim}\label{claim:eps/2 error}
    \((1-\frac 12\varepsilon)\|q-x_i\| \le \|F(q)-F(x_i)\|\le (1+\frac 12\varepsilon)\|q-x_i\|.\)
\end{claim}
\begin{proof}
The same as \eqref{eq:error-on-embedding}, we have 
\[
  \big| \|F(q)-F(x_i)\|^2-\|q-x_i\|^2 \big| \le \frac{17}{2}\eta \|q-x_i\|^2 = \frac{17}{24}\varepsilon \|q-x_i\|^2.
\]
For \(q\ne x_i,\) this gives \(\frac{\|F(q)-F(x_i)\|^2}{\|q-x_i\|^2}\in (1-\frac{17}{24}\varepsilon,1+\frac{17}{24}\varepsilon)\), since \(\sqrt{1-\frac{17}{24}\varepsilon}>1-\frac{\varepsilon}{2}\) and \(\sqrt{1+\frac{17}{24}\varepsilon}<1+\frac{\varepsilon}{2}\), the claim holds.
\end{proof}

\paragraph{Rational output rounding.}
% It remains to replace the intermediate image \(F(q)\) of a nonterminal
% query by a rational vector. 
% We turn this real-valued formula into a rational output map
% \(\widehat F\).  If \(q=x_j\in X\), return the same stored rational image
% \(\widehat F(x_j)\); otherwise, 
For \(q\notin X\) and every \(i\in[n]\), there exists a coordinate on
which \(q\) and \(x_i\) differ.  The difference in this coordinate is a
nonzero rational number whose denominator is at most \(2^{B+B_q}\).
This gives a lower bound \(2^{-B-B_q}\) for distances between \(q\) and
terminals. While
\(
    \Delta=2^{-(B+B_q)}
\) and
\(
    (m+1)2^{-p}\leq\frac{\varepsilon\Delta}{100},
\)
we may take \(p=O(B+B_q+\log m+\log(1/\varepsilon))\).
% Each coordinate of \(F(x_i)\) or \(F(q)\) is a rational combination of
% square roots of nonnegative rationals: the first \(m\) coordinates use
% \(1/\sqrt m\) and, for a nonterminal query, \(\rho\); the last uses
% \(\sqrt{\rho^2(1-\norm{w}^2)}\).  Using rational square-root
% approximations, compute each coordinate to absolute error less than
% \(2^{-(p+2)}\), and then round it to the nearest point of
% \(2^{-p}\mathbb{Z}\), with a fixed rule for ties.  Store the resulting
% \(\widehat F(x_i)\) for every terminal and evaluate \(\widehat F(q)\)
% in the same way for nonterminal queries.  Thus every reported image lies
% in \(2^{-p}\mathbb{Z}^{m+1}\). 
The  approximation steps
give coordinate error less than \(2^{-p}\), and therefore
\[
    \norm{\widehat F(z)-F(z)}
       <\sqrt{m+1}\,2^{-p}
       \leq\frac{\varepsilon\Delta}{100}
    \qquad(z\in X\cup\{q\}).
\]
For any terminal \(x_i\) , \(\norm{q-x_i}\ge \Delta\), the reverse
triangle inequality now gives
\begin{align*}
    \left|\norm{\widehat F(q)-\widehat F(x_i)}
          -\norm{F(q)-F(x_i)}\right|
       &\leq\norm{\widehat F(q)-F(q)}
              +\norm{\widehat F(x_i)-F(x_i)}\\
       &\leq\frac{\varepsilon\Delta}{50}
        \leq\frac{\varepsilon \|q-x_i\|}{50}.
\end{align*} 
Combining this rounding bound with Claim~\ref{claim:eps/2 error}, \(\widehat F\) satisfies the \(1\pm\varepsilon\)
terminal-distance guarantee.  
For \(q\in X\), the embedding \(\widehat F\) is the same as \(F\).
The distance guarantee follows directly from Claim~\ref{claim:eps/2 error}.
All coordinate approximations and grid
roundings take time polynomial in the input bit lengths and
\(1/\varepsilon\), namely \(\operatorname{poly}(n,d,B,B_q,B_\varepsilon,1/\varepsilon)\), this completes the proof to main theorem~\ref{thm:main-result-bit}.

Choose \(S\) to be the largest integer not exceeding
\(( \varepsilon/12)^{-2}\).  Then
\(S=\Theta(\varepsilon^{-2})\).
Substituting it into the bounds above gives
\(
    m+1=O\bigl(\varepsilon^{-2}\log n\bigr),
    L=n^{O(\varepsilon^{-2})}.
\)
The deterministic preprocessing, including the construction of the tests,
sign selection, and storage of the rounded terminal images, uses
\(
    n^{O(\varepsilon^{-2})}
       \operatorname{poly}\bigl(d,B,B_\varepsilon,1/\varepsilon\bigr)
\)
bit operations.  For each rational query of coordinate bit length at
most \(B_q\), the rounded extension can be evaluated in
\(
    \operatorname{poly}\bigl(n,d,B,B_q,B_\varepsilon,1/\varepsilon\bigr)
\)
bit operations by Lemma~\ref{lem:query-subgradient-bit}. Corollary~\ref{cor:main-result-bit} follows directly.

\section{Acknowledgment}

\paragraph{AI methodology}
We formulated the research questions and the overall solution
framework independently.  We subsequently used GPT-5.6 sol and
GPT-6 Astra to assist with proof development, verification of technical arguments and
calculations, exploration of alternative formulations, and language
editing.  The tool materially affected the development and presentation
of the technical sections, particularly Sections~3--7.  The authors
independently verified all mathematical claims, proofs, and references,
and take full responsibility for the correctness and originality of the
paper.

\bibliographystyle{alpha}
\bibliography{ref}

\appendix
\section{Rational Approximations to the Square Root and Exponential}
\label{app:rational-approximation-primitives}
We record elementary algorithms for approximating the square-root and
exponential functions using rational arithmetic. The height is controlled by the larger of the reduced numerator and
denominator. In particular, a rational number of height at most $H$ can be
represented using $O(H)$ bits, and all comparisons below can be performed
exactly using integer arithmetic.
\paragraph{Approximating a square root.}\label{approx:root}
\begin{fact}\label{fact:absolute-root-error}
Let $r>0$ be rational with height at most $H$, and let $b\geq 1$ be an
integer. There is an algorithm, running in time polynomial in $H+b$, that
returns a rational number $u$ such that
\(
    0\leq u-\sqrt{r}<2^{-b}.
\)
\end{fact}
\begin{proof}
    To obtain $u$, find the least nonnegative integer $q$ satisfying
\(
    q^2\geq r\,2^{2b},
\)
using binary search, and set $u=q/2^b$. Since $r<2^H$, the search can be
restricted to $0\leq q\leq 2^{H+b}$; its number of steps is $O(H+b)$.
The defining minimality of $q$ gives
\(
    (q-1)^2<r\,2^{2b}\leq q^2,
\)
and hence $0\leq u-\sqrt r<2^{-b}$.
\end{proof}
\begin{fact}
Let $r>0$ be rational with height at most $H$, and let $\theta>0$ be a rational with height \(H_\theta\). There is an algorithm, running in time polynomial in $H+H_\theta$, that
returns a rational number $u$ such that
\(
    \sqrt r \le u \le (1+\theta)\sqrt r.
\)    
\end{fact}
\begin{proof}
 Since $r\geq 2^{-H}$ and
$\theta\geq 2^{-H_\theta}$, choosing $b=H+H_\theta+1$ ensures
$2^{-b}\leq \theta\sqrt r$. Applying Fact~\ref{fact:absolute-root-error} directly with parameter \(r\) and \(b\). Consequently, the same algorithm returns a
rational $u$ satisfying
\(
    \sqrt r\leq u\leq (1+\theta)\sqrt r,
\)
in time polynomial in $H+H_\theta$.
\end{proof}

\paragraph{Approximating the exponential.}\label{approx:exp}
Let $x\in\mathbb{Q}$ have height at most $H$, let $R\geq 1$ be an integer
such that $|x|\leq R$, and let $b\geq 1$ be an integer.  There is an algorithm running in time $\operatorname{poly}(H,R,b)$ that
returns a rational number $u$ such that
\(
    |u-e^x|\le 2^{-b}.
\)    
\begin{proof}
Define the degree-$N$
Taylor polynomial
\[
    T_N(x)=\sum_{j=0}^{N}\frac{x^j}{j!},
    \qquad N=6R+b+4.
\]
Taylor's theorem gives
\[
    |T_N(x)-e^x|
    \leq e^R\frac{R^{N+1}}{(N+1)!}.
\]
Using $(N+1)!\geq ((N+1)/e)^{N+1}$ and $N+1\geq 6R$, we obtain
\[
    e^R\frac{R^{N+1}}{(N+1)!}
    \leq e^R\left(\frac{eR}{N+1}\right)^{N+1}
    \leq e^R\left(\frac{e}{6}\right)^{N+1}
    < 2^{2R-(N+1)}
    < 2^{-b}.
\]
Thus the rational number $e_b:=T_N(x)$ approximates $e^x$ with absolute
error less than $2^{-b}$. The sum can be evaluated exactly with rational
arithmetic. Its numerator and denominator have bit length
\(
    O\bigl(N(H+\log N)\bigr),
\)
so the computation takes time polynomial in $R$, $H$, and $b$.

\end{proof}

\end{document}